\documentclass[%
 reprint,
preprintnumbers,
nofootinbib,
aps,
prd,
showpacs,
superscriptaddress
]{revtex4-2}

\usepackage{array}[=2016-10-06]
\usepackage{graphicx}
\usepackage{dcolumn}
\usepackage{bm}
\usepackage{style}
\usepackage{bbm}
\usepackage{subfiles}
\usepackage{amsfonts}
\usepackage{tabularx}
\usepackage{multirow}
\usepackage{physics}
\usepackage{comment}
\usepackage{amssymb}
\usepackage{cleveref}
\usepackage{makecell} 
\usepackage{booktabs} 
\usepackage{ragged2e} 
\usepackage{orcidlink}
\usepackage{academicons}

\renewcommand{\arraystretch}{1.8}
\newcolumntype{C}[1]{>{\centering\let\newline\\\arraybackslash\hspace{0pt}}m{#1}}

\newcommand{\msun}{{\,\rm M_\odot}}

\newcommand{\kms}{\,{\rm km}\,{\rm s}^{-1}}
\newcommand{\cm}{\,{\rm cm}}
\newcommand{\metre}{\,{\rm m}}
\newcommand{\erg}{\,{\rm erg}}

\newcommand{\K}{\,{\rm K}}

\newcommand{\pc}{\,{\rm pc}}
\newcommand{\kpc}{\,{\rm kpc}}

\newcommand{\gram}{\,{\rm{g}}}

\newcommand{\eV}{\,{\rm eV}}

\newcommand{\GeV}{\,{\rm GeV}}

\newcommand{\cmsquarepergram}{\cm^2\gram^{-1}}

\newcommand{\mproton}{m_{\rm p}}

\renewcommand{\arraystretch}{1.8}
\newcolumntype{C}[1]{>{\centering\let\newline\\\arraybackslash\hspace{0pt}}m{#1}}
\newcommand{\Neff}{N_{\rm eff}}

\newcommand{\Mhalo}{M_{\rm halo}}
\newcommand{\Rhalo}{R_{\rm halo}}

\newcommand{\gfermion}{g_{\rm fermion}}
\newcommand{\lambdamfp}{\lambda_{\rm mfp}}
\newcommand{\second}{\,{\rm{s}}}
\newcommand{\km}{\,{\rm{km}}}

\newcommand{\rEbind}{r_{E_{\rm bind}}}

\newcommand{\Lambdacollexc}{\Lambda_{\rm coll-exc}}
\newcommand{\Lambdacollion}{\Lambda_{\rm coll-ion}}
\newcommand{\Lambdarecomb}{\Lambda_{\rm recomb}}
\newcommand{\Lambdabrem}{\Lambda_{\rm brem}}
\newcommand{\Pcollexc}{P_{\rm coll-exc}}
\newcommand{\Pcollion}{P_{\rm coll-ion}}
\newcommand{\Precomb}{P_{\rm recomb}}
\newcommand{\Pbrem}{P_{\rm brem}}
\newcommand{\xion}{X_{\rm ion}}
\newcommand{\Rrecomb}{R_{\rm recomb}}
\newcommand{\Rcollion}{R_{\rm coll-ion}}
\newcommand{\gatomic}{g_{\rm atomic}}

\def\sandip#1{\textbf{ \textcolor{orange}{[SR: {#1}]}}}

\newcommand{\vrel}{v_{\rm rel}}
\newcommand{\vloss}{v_{\rm loss}}
\newcommand{\Eloss}{{E_{\rm loss}}}

\newcommand{\Vvir}{v_{\rm vir}}

\newcommand{\lagrangian}{\mathcal{L}}

\newcommand{\Fmunuprime}{F_{\mu\nu}'}

\newcommand{\Amuprime}{A_\mu'}

\newcommand{\mAprime}{m_{A'}}

\newcommand{\alphaprime}{\alpha_\chi}
\newcommand{\gprime}{g_\chi}

\newcommand{\sigmaeff}{\sigma_{\rm eff}}
\newcommand{\mAdark}{m_{A'}}
\newcommand{\mchi}{m_\chi}
\newcommand{\alphachi}{\alpha_\chi}
\newcommand{\gchi}{g_\chi}

\newcommand{\tcoll}{t_{\rm coll}}

\newcommand{\hyptwofone}{{}_2F_1}

\newcommand{\Kn}{{\rm{Kn}}}
\newcommand{\tdyn}{t_{\rm dyn}}
\newcommand{\tcool}{t_{\rm cool}}

\newcommand{\kb}{k_{\rm B}}
\newcommand{\sigmam}{\sigma_m}

\newcommand{\sigmamhat}{\hat\sigma_{m}}
\newcommand{\sigmameff}{\sigma_{m,\rm{eff}}}

\newcommand{\sigmamdiss}{\sigma_{m,\rm{diss}}}

\newcommand{\sigmamdisshat}{\hat\sigma_{m,\rm{diss}}}
\newcommand{\sigmadiss}{\sigma_{{\rm diss}}}

\newcommand{\sigmams}{\sigma_{m,s}}
\newcommand{\etac}{\eta_c}
\newcommand{\tscatter}{t_{\rm scatter}}
\newcommand{\trelaxcore}{t_{r,c}}
\newcommand{\tscattercore}{t_{\rm{scatter},c}}

\newcommand{\rhonfw}{\rho_{\rm NFW}}

\newcommand{\vhat}{\hat v}
\newcommand{\Lambdahat}{\hat\Lambda}
\newcommand{\vlosshat}{\hat v_{\rm loss}}
\newcommand{\gheuristic}{g_{\rm FEL}}

\newcommand{\Ms}{M_s}
\newcommand{\Ls}{L_s}
\newcommand{\Lambdas}{\Lambda_s}

\newcommand{\Mstar}{M_*}
\newcommand{\rstar}{r_*}
\newcommand{\rhostar}{\rho_*}
\newcommand{\Lstar}{L_*}
\newcommand{\vstar}{v_*}
\newcommand{\Lambdac}{\Lambda_c}
\newcommand{\Mc}{M_c}
\newcommand{\rc}{r_c}
\newcommand{\rhoc}{\rho_c}
\newcommand{\Lc}{L_c}
\newcommand{\vc}{v_c}
\newcommand{\Ec}{E_c}
\newcommand{\Lambdastar}{\Lambda_*}
\newcommand{\Ectwiddle}{\Tilde{\Ec}}
\newcommand{\vctwiddle}{\tilde v_c}
\newcommand{\rhos}{\rho_s}
\newcommand{\rs}{r_s}
\newcommand{\vs}{v_s}

\newcommand{\Vmax}{V_{\rm max}}
\newcommand{\sigmamnought}{\sigma_{m,0}}
\newcommand{\sigmaidiss}{\sigma_{i,{\rm diss}}}

\newcommand{\Mhat}{\hat M}
\newcommand{\rhat}{\hat r}
\newcommand{\rhohat}{\hat \rho}
\newcommand{\Lhat}{\hat L}

\newcommand{\kappams}{\kappa_{m,s}}
\newcommand{\kappamhat}{\hat \kappa_m}
\newcommand{\that}{\hat t}
\newcommand{\uhat}{\hat u}
\newcommand{\rhatinneri}{\hat r_{{\rm inner},i}}
\newcommand{\rhatouteri}{\hat r_{{\rm outer},i}}

\newcommand{\tscatters}{t_{{\rm scatter},s}}
\newcommand{\tdyns}{t_{{\rm dyn},s}}

\newcommand{\tscattercorediss}{t_{\rm scatter,c,diss}}
\newcommand{\tcolldiss}{t_{\rm coll,diss}}

\newcommand{\Alum}{A_L}

\newcommand{\mchibar}{\Bar{m}_{\chi}}
\newcommand{\mphi}{m_\phi}

\newcommand{\fMaxwellBoltzmann}{f_{\rm MB}}

\newcommand{\Fcoll}{F_{\rm collapsed}}
\newcommand{\tlookback}{t_L}
\newcommand{\zform}{z_{{\rm form}}}
\newcommand{\Nsh}{N_{\rm sh}}
\newcommand{\msh}{m_{\rm sh}}
\newcommand{\zaccretion}{z_{\rm acc}}

\newcommand{\xvec}{{\bm x}}
\newcommand{\vvec}{{\bm v}}
\newcommand{\avec}{{\bm a}}

\newcommand{\qvec}{{\bm q}}

\newcommand{\dfdtcoll}{\left(\partial_t f\right)_{\rm coll}}
\newcommand{\nablax}{\nabla_{\xvec}}
\newcommand{\nablav}{\nabla_{\vvec}}

\newcommand{\uvec}{\bm{u}}
\newcommand{\wvec}{\bm{w}}

\newcommand{\Econst}{E_0}
\newcommand{\vconst}{v_0}
\newcommand{\sigconst}{\sigma_0}

\begin{document}


\title{The Cooling Curve is All You Need: An Effective Framework for Weakly Dissipative Self-Interacting Dark Matter and Dissipation-Accelerated Core Collapse}

\author{Sandip Roy\,\orcidlink{0000-0002-7638-7454}}
\email{sandiproy@ucsd.edu}
\thanks{Eric \& Wendy Schmidt AI in Science Fellow}
\affiliation{Department of Astronomy \& Astrophysics, University of California, San Diego, La Jolla, CA 92093, USA}

\author{Ethan O.\ Nadler\,\orcidlink{0000-0002-1182-3825}} \email{enadler@ucsd.edu}
\affiliation{Department of Astronomy \& Astrophysics, University of California, San Diego, La Jolla, CA 92093, USA}





\date{\today}

\begin{abstract}
Dissipative self interactions can accelerate the gravothermal core collapse process of self-interacting dark matter (SIDM) halos by orders of magnitude. Although phenomenological prescriptions for halo collapse have been developed and tested for specific dissipative models, a common, physically-motivated framework validated across qualitatively distinct dissipative physics is lacking. To address this, we develop an effective framework for weakly dissipative SIDM core collapse based primarily on the thermally averaged dissipation rate, i.e., the ``cooling curve." We calculate the cooling curves for three distinct dissipative models and run 426 gravothermal fluid simulations spanning their parameter spaces. After numerically calibrating the framework to simulations of a fiducial model, we predict the collapse times for the remaining two dissipative models without any recalibration, with typical errors below $\order{20\%}$. We then implement the framework in a semi-analytic subhalo population model.  We find that the cooling curve shape is imprinted on the mass-dependence of the subhalo core collapse fraction, which leads to a degeneracy between varying the elastic scattering cross section and the dissipative physics. 
Our results thus establish the cooling curve as a common, effective description of weakly dissipative SIDM and imply that upcoming measurements of halo profiles across a wide mass range will serve as a powerful probe of dark sector interactions. \href{https://github.com/sandipmroy/dissipative_sidm_analysis_scripts.git}{\faGithub} \href{https://zenodo.org/records/24326315}{\aiZenodoSquare}
\end{abstract}

\maketitle
 

\section{\label{sec:intro}Introduction}


Little is definitively known of the particle nature of dark matter (DM), despite DM comprising approximately 84\% of all matter in the Universe~\cite{Aghanim2018}. The collisionless, cold dark matter (CDM) model successfully explains the Cosmic Microwave Background (CMB) and large scale structure to sub-percent level precision~\cite{Aghanim2018,Adame2025DESIOscillations,Adame2025DESIMeasurements}. While there exists a large space of dark sector particle physics candidates that effectively behave like CDM on large scales (see Refs.~\cite{Nadler2026DarkStructure,Cirelli2024DarkMatter,Bertone2005ParticleConstraints} for reviews of candidates and their constraints), no discoveries of DM physics beyond gravitational effects have as yet been definitively made either terrestrially 
or indirectly via astrophysical observations. 

Among the vast space of dark sector models, self-interacting dark matter (SIDM) offers a compelling alternative to the collisionless CDM narrative. While preserving the successes of CDM on large scales, elastic self-interactions can significantly alter the inner densities of dark matter halos~\cite{Spergel1999ObservationalMatter,Tulin2018DarkStructure}. Remarkably, SIDM halos of a given mass can exhibit a range of inner density slopes from cored to cuspy~\cite{Roberts2025GravothermalCurves,Cruz2025DwarfBaryons}, in broad agreement with the observed diversity of dwarf galaxy inner densities~\cite{Oman2015TheCurves,Santos-Santos2020BaryonicCurves}. 

Unlike in CDM, an initially cuspy SIDM halo can efficiently transfer thermal energy between the inner and outer halo via elastic particle collisions which result in appreciable thermal conductivity and luminosity. Thus, given a strong-enough elastic scattering cross section, the inner regions of an SIDM halo will thermalise and form a constant density, isothermal core. This cored region has a greater velocity dispersion than the outer halo. As a result, the core transfers thermal energy outward, causing it to shrink and increase in velocity dispersion and density in a runaway process. Thus, core evolution continues until the inner halo densities and velocity dispersions become so great that the inner halo rapidly collapses. This ``gravothermal catastrophe'' has been modelled extensively via fluid and N-body simulation methods~\cite{Outmezguine2023}. Thus, given a distribution of formation times and initial inner densities, SIDM halos of a given mass naturally exhibit a range of inner densities from cored to cuspy, respectively corresponding to systems in the core-forming and core-collapsing stages of gravothermal evolution.

SIDM models are often characterised via two microphysical parameters: the cross section per dark particle mass $\sigmamnought \equiv \sigma_0/\mchi$ and the velocity scale defined by the ratio of the mediator mass to the dark matter mass $w = \mphi/\mchi$~\cite{Slone2023}.\footnote{We use natural units $c=\hbar=\kb=1$ throughout this article, unless otherwise stated.} The total cross section per unit particle mass is then written as follows, where $\vrel$ denotes the relative velocity:
\begin{align}
    \sigmam(\vrel) &= \frac{\sigmamnought}{\left[1+\left(\frac{\vrel}{w}\right)^2\right]^2}\,.\label{eq:sidm_cross_section}
\end{align}
This form of the total cross section can arise from an underlying Rutherford-like differential cross section~\cite{Feng:2009mn,Ibe:2009mk} which is commonly implemented in SIDM simulations using a viscosity cross section or effective cross section~\cite{Yang:2022hkm,Yang:2022zkd}.\footnote{This cross section only considers the $t$-channel in the dark fermion-massive mediator case, not the $u$-channel which may become relevant on cluster scales, as pointed out in Refs.~\cite{Girmohanta2022,Girmohanta2022FittingClusters}.}

Current data probe the elastic SIDM cross section over a wide range of velocity scales. In particular, galaxy cluster measurements from strong lensing and X-ray data yield upper limits of $\sigmam \lesssim 1\cm^2\gram^{-1}$ at $v\gtrsim 1000\kms$ to explain the density profiles, merger dynamics, and shapes of these systems~\cite{Peter2012CosmologicalObservations,Randall2008Constraints065756,Bradac2008RevealingMACSJ0025.4-1222,Kaplinghat2015DarkClusters,Sagunski2020Velocity-dependentGalaxies,Andrade2020ALensing,ODonnell2026AJ0138-2155}. At lower velocity scales, dwarf galaxy measurements allow for both weak self-interactions $\sigmam\lesssim 1\cm^2\gram^{-1}$ (the CDM limit), in which case halos remain CDM-like, or moderate self-interaction $10\cm^2\gram^{-1}\lesssim \sigmam \lesssim 200 \cm^2\gram^{-1}$, which lead to a mixture of cored and core-collapsed halos today~\cite{Turner2020TheSubhaloes,Yang:2022hkm,Nadler2025SIDMSimulations,Shah2023TheLambdaCDM}. Strong lensing at various scales also tests SIDM. Intriguingly, galaxy--galaxy lensing data (e.g.,\ using the gravitational imaging technique or flux ratio anomalies) indicate that some low-mass halos have central densities exceeding CDM predictions~\cite{Minor2020AnSDSSJ0946+1006,Gilman2026JWSTQuasars, Yu2026ThreeSatellites}, which may indicate core collapse (although alternative, non-dark matter explanations have been proposed~\cite{He2025NotJ0946+1006}). Meanwhile, on cluster scales, the statistics of strong-lensing caustics suggest CDM-like subhalo abundances and outer mass profiles, but enhanced inner densities~\cite{Meneghetti2020AnClusters,Meneghetti2023AClusters,Dutra2024Self-interactingDiscrepancy,Dutra2024Self-interactingDiscrepancy}. In addition, at high redshifts, numerous SIDM explanations for the population of little red dots and early supermassive black holes have been proposed~\cite{Balberg2002GravothermalHoles,Pollack2015SUPERMASSIVEMATTER,Choquette2019EarlySelf-interactions, Feng2025SeedingBaryons,Xiao2021SMBHMatter,Roberts2025EarlyMatter,Roberts2025LittleMatter,Jiang2025FormationHalos,Shen2025MassiveSignatures,Feng2025DarkDots}. Taken together, these probes of DM scattering on a wide range of scales only leave a finite region of SIDM parameter space open in the simplest elastic scattering models.

As these observations of DM structure become more sensitive, the spectrum of core-collapsed halos will be mapped out over a wide range of halo mass scales. This leads to the exciting possibility of probing dark sector interactions beyond elastic collisions with upcoming data. In this paper, we study one such class of DM microphysics beyond the standard SIDM paradigm, dark dissipation, and model its effects on gravothermal evolution. 

Models with dissipation in the dark sector are of interest because dissipative processes can occur naturally when particles are allowed to self-interact. For example, depending on the mass of the mediator field $\mphi$, dissipation will naturally occur for Yukawa-like SIDM models with elastic cross sections as in Eq.~\ref{eq:sidm_cross_section}. In particular, at sufficiently high velocity scales, if the incoming kinetic energy of the particles is greater than $\mphi$, this will kinematically allow $\mphi$ to be produced and radiated away if the optical depth is low enough. Similarly, in dark sector models with light or even massless mediators such as atomic dark matter~\cite{Kaplan2009AtomicMatter,Fan2013Double-DiskMatter}, mirror twin Higgs~\cite{Chacko2021DirectModels}, and dark fermion dark matter~\cite{Cheng2019}, dark plasmas can form within halos and dissipate efficiently~\cite{Ghalsasi2017ExploringAtoms,Roy2023SimulatingAnalogs,Roy2024Aggressively-DissipativeGalaxies,Guerra2026ProbingGalaxies}, enhancing the inner halo densities and altering the distribution of substructure~\cite{Gemmell2024DissipativeSubhalos,Fernandez2024DarkGap}. These strongly dissipative models, however, are typically constrained to a fraction of the total dark matter to avoid structure formation constraints~\cite{Cyr-Racine2012TheMatter,Cyr-Racine2014ConstraintsCosmology,Bansal2022PrecisionMatter,Greene2024Ratio-preservingConcordance,Barron2026PushingConstraints}. 

An alternative paradigm where all dark matter particles can dissipate is the weakly dissipative SIDM regime. Here, the dark matter particles can undergo both elastic and dissipative two-body self interactions. 
This class of dissipative SIDM and inelastic-scattering SIDM has previously been studied with fluid simulations~\cite{Essig2018,Schmidt2026CoolingHalos,Batteas2026Core-collapseHalos} as well as N-body simulations~\cite{Shen2021DissipativeGalaxies,Shen2024DissipativeGalaxies,Xiao2021SMBHMatter,Choquette2019EarlySelf-interactions,Medvedev2014CosmologicalMatter,Vogelsberger2019EvaporatingMatter,Blennow2017Self-interactingProblems,Zhang2017Self-interactingConstraints,ONeil2023EndothermicHaloes,Leonard2024VaryingHaloes,Schmidt2026CoolingHalos,Rosenlyst2026Self-InteractingSimulations,Koushal2026CosmologicalMatter}. These studies have demonstrated that dissipation can significantly accelerate gravothermal core collapse and enhance inner densities. For inelastic models with fixed energy loss per dissipative collision, \citet{Essig2018} developed an empirical fit to the simulated core collapse times of models with constant cross sections, focusing on the regime where the threshold relative velocity for dissipative scattering is small compared to the typical halo dispersions. \citet{Batteas2026Core-collapseHalos} then developed a phenomenological, semi-analytic prescription of the collapse time for the same class of models, accounting for velocity-dependent elastic and inelastic scattering.

However, existing dissipative collapse prescriptions are phenomenological and have been developed and tested on specific models, so their applicability across qualitatively distinct dissipative mechanisms remains untested. 
In this context, it is timely to develop and validate a general, physical framework which can capture two-body scattering-based dissipation in a model-agnostic manner so that the possibility of dark sector dissipation can be explored more broadly with upcoming data.

In this study, we demonstrate that the thermally averaged two-body dissipation rate, which we denote by the cooling curve $\Lambda(v)$, captures the essential dissipative physics of the particle model for the purposes of modeling halo evolution. The cooling curve, via a thermal average, includes information about the dissipative two-body scattering cross section, $\sigmadiss$ and the energy lost in each dissipative interaction. An analogous quantity is frequently studied in the context of baryons in the interstellar medium and circumgalactic medium~\cite{Cen1992AMethodology,Sutherland1993CoolingPlasmas,Katz1995CosmologicalTreeSPH,Draine2011PhysicsMedium,Wiersma2009ThePlasmas}, but has only recently been considered in the context of dissipative dark sectors~\cite{Fan2013Double-DiskMatter,Shen2021DissipativeGalaxies,Rosenberg2017CoolingSector,Ryan2021MolecularMatter,Gurian2021MolecularMatter,Ryan2021MolecularDarkKROME,Roy2023SimulatingAnalogs,Bramante2024TheObjects,Bramante2024DissipativeObjects,Buckley2025Force-feedingMatter,Barron2026PushingConstraints,Iop2026TowardsLimit,Schmidt2026CoolingHalos,Batteas2026Core-collapseHalos,Rosenlyst2026Self-InteractingSimulations,Koushal2026CosmologicalMatter}. In existing N-body and fluid simulations of such dark sectors, the cooling curve is typically the very quantity used to model dissipation. However, no currently existing work relates the cooling curve broadly across qualitatively different dissipative models and explores its general relation to halo evolution in the weakly dissipative regime. That is the purpose of this study.

Akin to the Standard Model, different dissipative and radiative processes result in different ``templates'' for the cooling curve shape. For example, processes like bremsstrahlung give rise to power law cooling rates as a function of velocity dispersion, while atomic transitions and collisional processes yield localized peaks. To study the space of plausible cooling curve shapes, we consider three qualitatively different microphysical models in this paper. The velocity dependence of their cooling curves and their overall normalisations determine the impact and strength of dissipation on halo scales and the degree to which gravothermal collapse is accelerated. After defining some reference quantities in Sec.~\ref{sec:reference_quantities}, we describe the cooling curves of these models in Sec.~\ref{sec:dissipative_models}.

We then develop an effective, theoretical model to calculate the core collapse times for dissipative SIDM. The effective model only takes as input the cooling curve of the model and two numerically calibrated parameters. The two parameters are calibrated using fluid simulations of our fiducial dissipative model and the same parameters are used for all three dissipative models simulated. We run $426$ fluid simulations across all three models and across their individual parameter spaces and find that the effective model is able to predict core collapse timescales to within $\lesssim 20\%$ accuracy. It is tested across several orders of magnitude in dissipative cross section, velocity dispersion scale, and collapse timescale, and is robust to different cooling curve shapes. We outline the fluid simulation methodology in Sec.~\ref{sec:numerical_sim_method} and the effective model and its calibration in Sec.~\ref{sec:effective_model}.

Using this cooling curve-based effective model, we then model the astrophysical consequences of different weakly dissipative SIDM models in Sec.~\ref{sec:astro_implications}. We show that the velocity dependence of the cooling curve is imprinted on the distribution of collapsed subhalo fractions at different masses: at velocity scales where the cooling curve shape becomes relevant, the corresponding mass scales of halos show a greater collapse fraction. Thus, our results demonstrate how the collapsed halo distribution of existing SIDM models is altered in a mass-dependent manner by introducing dissipative physics. Finally, we discuss and conclude in Sec.~\ref{sec:conclusion}. 



\vspace{-1em}
\section{Reference Quantities\label{sec:reference_quantities}}

Throughout this study, we will work with dimensionless quantities in order to focus on the velocity dependence of the cooling curve for different microphysical models independently of halo masses and densities. Here, we briefly define reference quantities derived from the scale radius $\rs$ and density $\rhos$ from the Navarro-Frenk-White (NFW) density profile~\cite{Navarro1997AClustering}:
\begin{align}
    \rhonfw(r) &= \frac{\rhos}{\left(\frac{r}{\rs}\right)\,\left(1 + \frac{r}{\rs}\right)^2}\,.
\end{align}

The derived reference quantities for the halo are 
\begin{align}
    \Ms &= 4\pi \rs^3 \rhos,\label{eq:Ms}\\
    \vs &= \rs\sqrt{4\pi G\rhos}\approx 2.15\Vmax\,,\label{eq:vs}\\
\end{align}
where $\Ms$, $\vs$ are the derived mass and velocity. The derived self-interaction parameters are
\begin{align}
    \sigmams &= ({\rhos\rs})^{-1}\,,\label{eq:sigmams}\\
    \kappams &= \frac{\rhos\vs^3 \sigmams}{(4\pi G)} \equiv \frac{\vs}{\sigmams} \,,\label{eq:kappams}\\
    \Ls &= {\Ms \vs^2}\cdot{\rhos\sigmams\vs}\,,\label{eq:Ls}\\
    \Lambdas &= \frac{\Ls}{4\pi \rs^3\,\rhos^2}\equiv \sigmams\vs^3\,\label{eq:Lambdas},
\end{align}
where $\sigmams$, $\kappams$, $\Ls$, and $\Lambdas$ denote the derived cross section over mass, thermal conductivity, luminosity, and thermal dissipation rate. We also express the scale velocity $\vs$ in terms of the maximum NFW circular velocity $\Vmax$ via the relation $\vs \approx 2.15\Vmax$, as $\Vmax$ is the quantity often used in observational studies (see App.~\ref{sec:nfw_properties} for more details).

We also define two reference timescales associated with the NFW scale radius and density as follows:
\begin{align}
    \tscatters &= ({\rhos\sigmams\vs})^{-1}\,,\\
    \tdyns &= (4\pi G\rhos)^{-1/2}\,.
\end{align}

Here, $\tscatters$ denotes a scattering timescale and $\tdyns$ denotes a gravitational timescale. These timescales contextualize the reference quantities, e.g., $\vs = \rs/\tdyns$, and $\Ls = \Ms\vs^2/\tscatters$.

\section{\label{sec:dissipative_models}Cooling Curves for Dissipative SIDM Models}

\begin{figure*}[t!]
\centering
\includegraphics[width=\textwidth]{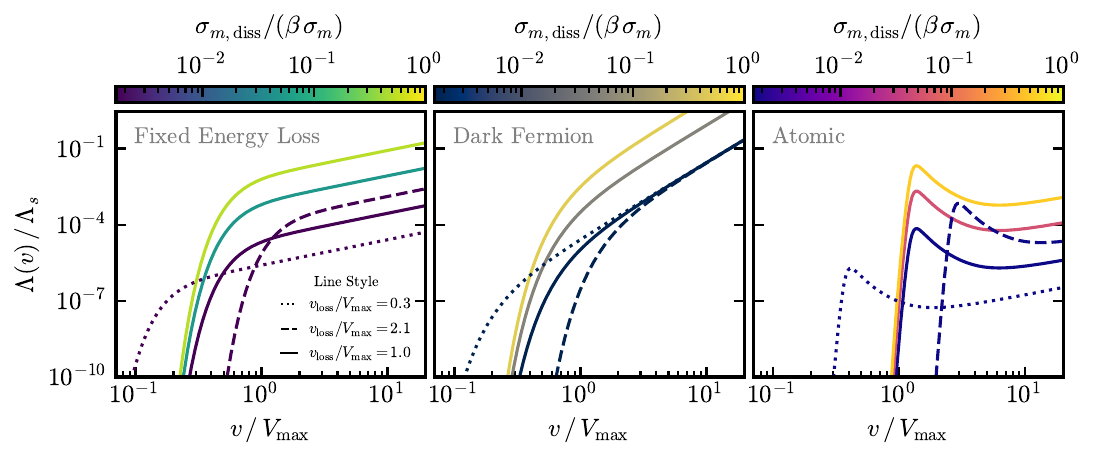}
\vspace{-2em}
\caption{\justifying
\label{fig:cooling_curves} The dimensionless cooling curves, $\Lambda(v)/\Lambdas$, of the fixed energy loss, dark fermion, and atomic models, where the reference dissipation rate $\Lambdas$ is defined in Eq.~\ref{eq:Lambdas}. We vary over the dissipative-to-elastic cross section ratio $\sigmamdiss/\beta\sigmam$ and the cutoff velocity $\vloss$, where the line style represents the $\vloss$ value and the line color represents the $\sigmamdiss/\beta\sigmam$ value. $\sigmamdiss$ is the effective dissipative cross section over mass (see Sec.~\ref{sec:dissipative_models}), $\sigmam$ is the elastic cross section over mass, and $\beta=0.75$ is the dimensionless conductivity calibration (see Sec.~\ref{sec:numerical_sim_method}). For all models, at low velocities $v \ll \vloss$, the cooling becomes exponentially suppressed. At high velocities $v\gg \vloss$, the cooling curves follow a power law for which the dark fermion model has the steepest slope. Varying $\sigmamdiss/\beta\sigmam$ alters the normalization of the curves for all models. Varying $\vloss$ alters both the normalization and cutoff velocity for the fixed energy loss and atomic models because the microphysics that sets $\vloss$ also sets the energy lost in each dissipative interaction. For the dark fermion model, the microphysical parameters setting $\vloss$ and the energy lost per interaction can be decoupled so $\vloss$ only alters the cutoff of the cooling curve, not the normalization. \href{https://github.com/sandipmroy/dissipative_sidm_analysis_scripts/blob/main/dsidm_parameter_space.ipynb}{\faFileCode[regular]}
}\vspace{-1em}
\end{figure*}

For a given self-interacting dark sector, the two-body dissipative physics relevant to halo evolution is described by the following thermally-averaged dissipation rate $\Lambda(v)$:
\begin{align}
    \Lambda(v) &= \frac{1}{\rho^2}\sum_i \expval{n_{a_i} n_{b_i} E_{{\rm loss},i}(\vrel)\, \sigmaidiss(\vrel)\,\vrel}\, ,\label{eq:general_cooling_curve_equation}
\end{align}
where we sum over all two-body dissipative interactions indexed by $i$, $n_{a_i}$ and $n_{b_i}$ are the number densities of the two incoming particle species $a_i$ and $b_i$ involved in interaction $i$, $\vrel$ is the relative velocity between the incoming particles, $E_{{\rm loss},i}(\vrel)$ is the energy dissipated in the process, $\sigmaidiss(\vrel)$ is the velocity-dependent dissipative interaction cross section, and $\expval{\mathcal{O}}$ denotes a thermal average of a quantity $\mathcal{O}$ assuming that the velocity distribution of microphysical particles follow a Maxwell-Boltzmann distribution with velocity dispersion $v$.

Eq.~\ref{eq:general_cooling_curve_equation} captures the dissipative effects of all two-body interactions. For all models where two-body scattering dominates the dissipative physics, one can simplify Eq.~\ref{eq:general_cooling_curve_equation} to the following form (see App.~\ref{sec:cooling_curve_derivation_app} for details):
\begin{widetext}
\begin{align}
    \Lambda &= \frac{4}{\sqrt{\pi}}{\sigmamdiss}\,v^3\cdot g\left(\frac{v}{\vloss}\right)\, \approx 7.2\times 10^{-33}\cdot \frac{\erg \second^{-1}\cm^3}{\left({\GeV}/{c^2}\right)^2}\cdot g\left(\frac{v}{\vloss}\right) \,\left(\frac{\sigmamdiss}{\cm^2\gram^{-1}}\right)\left(\frac{v}{ \km\second^{-1}}\right)^3 \label{eq:parametrised_cooling_curve_eq}
\end{align}
\end{widetext}
where we have defined two constant derived parameters $\sigmamdiss$ and $\vloss$. $\sigmamdiss$ is a dimensionful constant derived from $\sigmadiss(v)$ and with the same dimensions as a cross section divided by the particle mass. Below, we calculate this quantity for each dissipative SIDM model considered in this work; note that, in general, $\sigmadiss(v)$ differs from $\expval{\sigmadiss}/\mchi$. Next, $\vloss$ has the same dimensions as a velocity and is the characteristic velocity scale below which dissipation is exponentially suppressed in many models. For example, for Standard Model atomic cooling processes, $\vloss^2\approx 10^4\K\cdot\kb/\mproton$, where $\mproton$ is the proton mass and $10^4 \K$ is the well-known cutoff temperature for atomic cooling~\cite{Katz1995CosmologicalTreeSPH}. The function $g(v/\vloss)$ is a dimensionless function of the velocity ratio $v/\vloss$ and is typically less than order unity in magnitude. For $v\ll \vloss$, $g(v/\vloss)\ll 1$ and thus dissipation is exponentially suppressed; hence, we will refer to $\vloss$ as the cutoff velocity. 
All the velocity dependence of the microphysics and the thermal average is thus absorbed into the dimensionless function $g(x)$. In the case of multiple two-body dissipative processes, $g(x)$ often amounts to a sum over several dimensionless velocity-dependent functions for different dissipative processes $i$, which we denote by $g_i(x)$. We will demonstrate an example of such a model.

With Eq.~\ref{eq:parametrised_cooling_curve_eq}, we can define a dimensionless cooling curve using the reference quantities defined in Sec.~\ref{sec:reference_quantities}:
\begin{align}
    \Lambdahat &= \frac{\Lambda}{\Lambdas} = \frac{4}{\sqrt{\pi}}\,\sigmamdisshat\,\vhat^3\cdot g\left(\frac{\vhat}{\vlosshat}\right)\,,
\end{align}
where the hatted quantities are dimensionless ratios with the NFW scale quantities, i.e., $\sigmamdisshat = \sigmamdiss/\sigmams$ and $\vhat = v/\vs$. Such a dimensionless form will help investigate the impact of different effective parameters on the shape of the cooling curve.

A primary goal of this study is to develop a model-agnostic understanding of how the shape cooling curve impacts gravothermal halo evolution and collapse. For this purpose, in the following subsections, we calculate the dissipation rates for three example microphysical models that lead to qualitatively different cooling curves: a fixed energy loss model, a dark fermion model, and an atomic cooling-inspired model. Each will have different cooling curve shapes.

\subsection{\label{sec:FEL_model}Fixed Energy Loss Model}


The fixed energy loss model is identical to the dissipative model from Refs.~\cite{Essig2018,Das2018NewScattering,Batteas2026Core-collapseHalos}. We adopt this model as our fiducial dissipative model because it is one of the most studied dissipative SIDM models and we can compare our results to existing literature. The model consists of a single-particle dark sector of mass $\mchi$, an elastic interaction cross section per mass $\sigmam$ and dissipative cross section per mass $\sigmam'$. In this model, the dissipative cross section $\sigma'$ is velocity-independent and each dark sector particle interaction releases a fixed amount of energy $\Eloss$ after every collision if the incoming particles have a total center-of-momentum frame kinetic energy than $\Eloss$. This threshold results in the kinematic constraint
\begin{align}
    \vrel \geq 2\vloss\,,
\end{align}
where $\vloss = \sqrt{\Eloss/\mchi}$. 

This dissipative phenomenology can occur in multi-state dark sector models with non-zero mass-splitting between two states $\chi_1$ and $\chi_2$ (assuming  $m_{\chi_2}>m_{\chi_1}$), a non-zero interaction cross section for the process $\chi_1+\chi_1\rightarrow \chi_2+\chi_2$, and a mediator of mass lower than the splitting. In such models, the lower-mass states can up-scatter to the higher-mass states if the kinetic energy is greater than the mass splitting and then promptly de-excite by radiating away the light mediator, thereby dissipating away a fixed energy set by the mass splitting~\cite{Das2018NewScattering,Batteas2026Core-collapseHalos}. It is a special case of the broader set of multi-state dark sector models studied in terrestrial and astrophysical contexts~\cite{Smith2001InelasticMatter,Tucker-Smith2005StatusMatter,Finkbeiner2007ExcitingSignal,Cui2009CandidatesMatter,Barello2014AScattering,Bramante2016InelasticEnergy,Alvarez2020AstrophysicalMediator,Blennow2017Self-interactingProblems,Medvedev2010OnEigenstates,Medvedev2010EvaporationPotential,Medvedev2014OnParticles,Medvedev2014CosmologicalMatter,Schutz2015Self-scatteringState,ONeil2023EndothermicHaloes}.

This particle microphysics results in the following thermally averaged cooling rate for a fluid/gas of dark matter particles interacting under a Maxwell-Boltzmann distribution (see App.~\ref{sec:cooling_curve_derivation_app} for a derivation):\footnote{Note that this is the same rate as Ref.~\cite{Essig2018} but is a factor of two different from Ref.~\cite{Batteas2026Core-collapseHalos}. The reason is because we implicitly double count the number of two-body collisions, as pointed out in Ref.~\cite{Batteas2026Core-collapseHalos}. Because we are only interested in the dependence on cooling curve shape, we implicitly absorb the factor of two into our definition of $\sigmamdiss$.}
\begin{align}
    \Lambda(v) &= \frac{4}{\sqrt{\pi}}  \,\sigmamdiss\, v^3 \,\gheuristic\left(\frac{v}{\vloss}\right)\label{eq:fel_model_cooling_rate_v}
\end{align}
where 
\begin{align}
    \gheuristic(x) &= x^{-2}\,\left(1 + x^{-2}\right)\,e^{- 1/x^{2}}\label{eq:fel_g_function}\,.
\end{align}

We plot the fixed energy loss cooling curve for different particle parameter choices in Fig.~\ref{fig:cooling_curves}. Varying over $\sigmamdiss$ alters the normalisation of the cooling rate. Greater $\sigmamdiss$ results in more frequent collisions which enhance dissipation rates. Varying $\vloss$ alters both the normalisation and the cut-off velocity of the cooling curve. This is because lower $\vloss$ means less energy dissipated per collision but also a lower kinematic threshold to initiate dissipation, lowering both the threshold velocity for dissipation as well as the overall dissipation strength. The opposite effect occurs when increasing $\vloss$. 

The cooling function has two different asymptotic forms at high and low velocities. At large velocities $v\gg \vloss$, the cooling rate scales like $\Lambda \propto v$, akin to electron-proton bremsstrahlung in the Standard Model. At low velocities $v\ll \vloss$, the cooling rate scales like $\Lambda \propto v^{-1}e^{-\vloss^2/v^2}$ and is thus exponentially suppressed.

In order for dissipation on galactic scales to be appreciable for this model, the virial velocity scale of the halo $\Vvir$ must greater than the cutoff velocity scale $\vloss$ and the overall normalisation determined by $\sigmadiss/\mchi$ and $\vloss$ must be appreciable enough to result in efficient dissipation. 

\subsection{Dark Fermion Model\label{sec:dark_fermion}}

In order to probe a qualitatively different velocity-dependent cooling curve shape, we consider a model for which there is a single dark fermion which is coupled to a massive dark vector mediator via the following Lagrangian:
\begin{align}
        \lagrangian &\supset \bar\chi \,(i\gamma^\mu D_\mu - m_\chi)\,\chi - \frac{1}{4}(\Fmunuprime)^2 - \frac{1}{2}m_{A'}^2(A'_\mu)^2
\end{align}
where $\Fmunuprime$ is the dark electromagnetic tensor for the dark photon $\Amuprime$ and $D_\mu = \partial_\mu - i \gprime \Amuprime$. We define the dark fine structure constant as $\alphaprime = \gprime^2/(4\pi)$ in direct analogy to the Standard Model. This is identical to the model studied in~\citet{Cheng2019} and a subset of those studied in~\citet{Iop2026TowardsLimit}.

The scattering-based cooling physics for this model includes one dominant process: dark Bremsstrahlung between $\chi$ particles.\footnote{There could also be inverse Compton scattering with dark photons but cosmological bounds on $\Neff$ from Planck~\cite{Aghanim2018} require the dark photon temperature, $T_{\gamma_{\rm D}}$, remains below a threshold value~\cite{Cheng2019}: $T_{\gamma_{\rm D}} \lesssim 0.5\, T_{\rm cmb}$. At the densities and virial temperatures of galactic halos, inverse Compton scattering rates are typically small compared to dark bremsstrahlung. More importantly, we are mainly interested in studying a qualitatively different cooling curve shape than that of the fixed energy loss model so the current form is more than sufficient.} In the non-relativistic and zero-mass limit, the Bremsstrahlung rate for an ionised electron plasma is known~\cite{Haug1975} and we simply substitute the analogous mass and coupling constant for our dark sector. However, for temperatures comparable to and below the mediator mass, the bremsstrahlung rate is suppressed, which we model phenomenologically by adding an exponential cut-off, $e^{-\mAprime/T}$, following the approach in Ref.~\cite{Cheng2019}. This results in the following dissipation rate, which we express in the same form as Eq.~\ref{eq:parametrised_cooling_curve_eq}:
\begin{align}
    \Lambda(v) &= \frac{4}{\sqrt{\pi}} \,\sigmamdiss \,v^3 \,\gfermion\left(\frac{v}{\vloss}\right),\label{eq:darkfermion_cooling_rate}
\end{align}
where
\begin{align}
    \sigmamdiss &= 8 \frac{\alphaprime^3}{\mchi^3},\\
    \vloss &= \left(\frac{\mAprime}{\mchi}\right)^{1/2},\\
    \gfermion(x) &= \exp\left({-1/{x^{2}}}\right).\label{eq:g_function_dark_fermion}
\end{align}

Comparing the form of this cooling curve to the fixed energy loss model curve in Eq.~\ref{eq:fel_model_cooling_rate_v}, the asymptotic temperature scaling for the dark fermion model at high velocities has the steeper velocity dependence $\Lambda\propto v^3$, instead of $\Lambda \propto v$. The other significant difference is that $\vloss$ depends on $\mAprime$, a parameter which does not appear in $\sigmamdiss$. Thus, $\vloss$ can be decoupled from the overall dissipative strength unlike the fixed energy loss model for which both effects are coupled.

This dependence is demonstrated in the middle panel of Fig.~\ref{fig:cooling_curves}. We vary over several the effective parameters $\sigmamdiss$ and $\vloss$ separately. Increasing (decreasing) $\vloss$ solely increases (decreases) the cut-off temperature of the dissipation rate without changing the asymptotic dissipation strength and overall normalisation. Increasing (decreasing) $\sigmamdiss$ increases (decreases) the overall normalization of the cooling rates without altering the cutoff temperature. Thus, the dark fermion model decouples these two decreases of freedom and has a fundamentally different asymptotic velocity dependence than the fixed energy loss model.

\subsection{\label{sec:atomic_dark_matter}Atomic Model}

In order to explore a more complex cooling curve, we consider a minimal atomic dark sector as in~\cite{Kaplan2009AtomicMatter}. In this model, the total dissipation rate is a sum over four different collisional dissipation rates: collisional excitation, collisional ionisation, electron-proton recombination, electron-proton bremsstrahlung.\footnote{We ignore the inverse Compton scattering with dark CMB photons for the same reasons as the dark fermion case in Sec.~\ref{sec:dark_fermion}.} These processes are the dominant two-body cooling processes in atomic dark matter models~\cite{Rosenberg2017CoolingSector,Ryan2021MolecularMatter,Gurian2021MolecularMatter,Ryan2021MolecularDarkKROME,Barron2026PushingConstraints}. 

Because we are interested in the shape of the cooling curve, we adapt the typical atomic dark matter cooling curve to extract the velocity dependence via the function $\gatomic(v/\vloss)$. To simplify, we use the typical Standard Model two-body rates used in N-body hydrodynamic codes~\cite{Black1981TheClouds,Spitzer1978PhysicalMedium,Osterbrock1989AstrophysicsNuclei,Cen1992AMethodology,Verner1996AtomicTemperature,Rybicki1986RadiativeAstrophysics,Katz1995CosmologicalTreeSPH,Hopkins2017FIRE-2Formation,Rosenberg2017CoolingSector}, in the absence of metal, Helium, and molecular cooling, 
and reformulate the total rate in the following form:
\newcommand{\sigmami}{\sigma_{m,i}}
\begin{align}
    \Lambda(v) &= \frac{4}{\sqrt{\pi}} \,\sigmamdiss\, v^3\,\gatomic\left(\frac{v}{\vloss}\right),\label{eq:atomic_cooling_rate}
\end{align}
where
\begin{align}
    \gatomic(x) &= \sum_i \,g_i\left(x\right).
\end{align}
The $i$ index in the summation for $\gatomic(x)$ represents the different dominant two-body dissipative processes: collisional ionisation, collisional excitation, recombination, and bremsstrahlung. Because we are primarily interested in investigating the effect of the cooling curve shape on halo evolution, we do not directly use the exact constants and prefactors in the Standard Model (SM). Instead, we simply scale the overall normalization of the SM cooling curve and its intrinsic cutoff velocity scale $\vloss$. We provide the functional forms for $g_i(x)$ and further details in App.~\ref{sec:cooling_curve_derivation_app}.

The shape of the atomic cooling curve is shown in the right panel of Fig.~\ref{fig:cooling_curves}. Increasing (decreasing) $\sigmamdiss$ increases (decreases) the height of the cooling curve and thus the overall dissipation rate accordingly. Increasing (decreasing) $\vloss$, however, increases (decreases) both the cooling curve cutoff velocity and the overall normalization of the cooling curve. This is because, physically, increasing $\vloss$ amounts to increasing the Hydrogen binding energy, which also increases the intrinsic energy dissipated in every dissipative interaction. 
The asymptotic velocity dependence at high velocities $v\gg \vloss$ is $\Lambda \propto v$, identical to the fixed energy loss curve. The atomic model is thus similar to the dependence in the fixed energy loss model but with a velocity-dependent threshold and dissipation energy.

\begin{figure}[t!]
\centering
\includegraphics[width=0.495\textwidth]{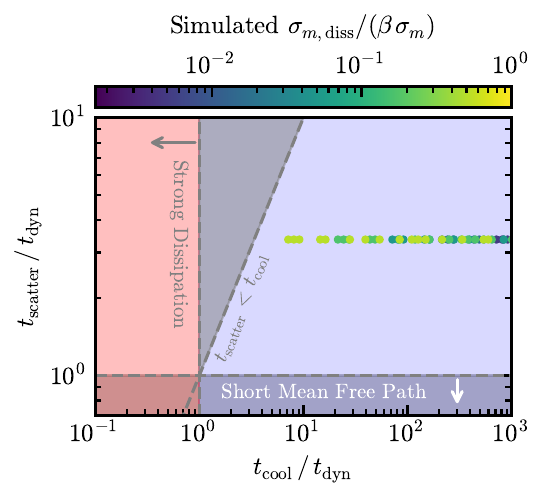}
\vspace{-2em}
\caption{\justifying
\label{fig:timescales} 
Parameter space of elastic scattering timescale ratio $\tscatter/\tdyn$ and cooling timescale ratio $\tcool/\tdyn$. The large (small) mean free path regimes are the parameter space regions where the scattering timescale $\tscatter$ is greater (lower) than the halo dynamical timescale $\tdyn$, and the weak (strong) cooling regimes are the regions where the cooling timescale $\tcool$ is greater (less) than $\tdyn$. This study focuses on the right-most wedge of the parameter space where $\tcool > \tscatter > \tdyn$. A subset of the simulated fixed energy loss models are shown as points, colored by their dissipative cross section ratios $\sigmamdiss/\beta\sigmam$ ($\beta=0.75$) and varied over the $\vloss$ range in Tab.~\ref{tab:params}. Broadly, the greater the cross section ratio $\sigmadiss/\beta\sigmam$, the lower the cooling time ratio $\tcool/\tdyn$ for fixed $\vloss$. \href{https://github.com/sandipmroy/dissipative_sidm_analysis_scripts/blob/main/dsidm_parameter_space.ipynb}{\faFileCode[regular]}
}
\vspace{-1em}
\end{figure}

What makes the atomic model different to both the fixed energy loss model and the dark fermion model is the aggressive cutoff in dissipation at low velocities as well as the presence of a collisional peak at intermediate velocities. The collisional peak occurs because collisional excitation dominates the cooling at intermediate velocities, while bremsstrahlung dominates at high temperatures, resulting in the characteristic power law cooling rate. Thus, the atomic cooling curve has a more complex shape than the other models and serves as an incisive test of our cooling curve-based halo evolution model.

\subsection{Delineating the Weakly Dissipative, Long-Mean-Free-Path Regime\label{sec:valid_regimes}} 

Throughout this work, we focus on the long mean free path (LMFP) regime for elastic scattering and the weakly dissipative regime for dissipative processes in dark matter halos. We define both regimes via the following set of characteristic timescales:
\begin{align}
\tscatter&\sim 1/\rho\sigmam v\,, \label{eq:tscatter}\\
\tdyn &\sim 1/\sqrt{4 \pi G \rho}\,,\label{eq:tdyn}\\
\tcool &\sim \frac{n T}{\Lambda \rho^2} = \frac{3}{2}\frac{v^2}{\Lambda \rho}\,.\label{eq:tcool}
\end{align}

The LMFP regime is the regime of inefficient elastic scattering where the local elastic scattering timescale is greater than the local gravitational dynamical timescale, i.e., $\tscatter > \tdyn$. This ensures that the local region of the halo has time to gravitationally ``respond" to elastic scattering dynamics. The weakly dissipative regime is the regime where the cooling timescale is greater than both the dynamical timescale and the elastic scattering timescale, so dissipative effects are always subdominant locally and the system is able to gravothermally equilibrate in response to dissipation. Thus, the LMFP, weakly dissipative regime is defined as follows:
\begin{align}
    \tcool > \tscatter > \tdyn\,.
\end{align}

In Fig.~\ref{fig:timescales}, we display the parameter space that captures cooling, scattering, and gravitational dynamics in a two-dimensional plot. The vertical axis is the ratio of the scattering timescale $\tscatter$ with the halo dynamical timescales $\tdyn$ while the horizontal axis is the ratio of the cooling timescale $\tcool$ with the dynamical timescale. The LMFP regime is the upper region of the plot where $\tscatter/\tdyn >1$. The weakly dissipative regime is the right-most light blue-colored region of the plot where $\tcool>\tdyn$ and $\tscatter < \tcool$; this region is the focus of this study.
The LMFP and efficiently dissipative regime where $\tcool \lesssim \tscatter$ is colored in gray and this is the regime both scattering and dissipation are less efficient than the gravitational dynamics, but dissipation is more efficient than elastic scattering. We do not model this region of parameter space but several N-body simulations have explored this regime~\cite{Shen2021DissipativeGalaxies,Shen2024DissipativeGalaxies,Schmidt2026CoolingHalos}.

We also plot colored points indicating the cooling and scattering timescales for the fiducial fixed energy loss fluid simulations of an isolated halo that we present later in this study. To calculate the scattering and cooling timescales of these models we assume a velocity dispersion of $v/\vs=0.3$, which is typical of the inner isothermal core for thermalised SIDM halos, as well as a large inner density of $\rhonfw(r=0.01\,\rs)\approx 10^2\rhos$, which is greater than the typical SIDM core densities during the core evolution phase. We use this inner density to be conservative because the relevant timescale ratios scale inversely with inner density: $\tcool/\tdyn\propto v^2/\Lambda \rho^{1/2}$ and $\tscatter/\tdyn\propto 1/\rho^{1/2} \sigmam v$. Since the simulated parameters for the fixed energy loss model lie within the valid wedge of the parameter space in Fig.~\ref{fig:timescales}, our simulations will be in the weakly dissipative, LMFP regime throughout the core evolution phase. The same is true of all simulations presented below. across the three dissipative models we study. 


\begin{table}[t!]
\centering
\renewcommand{\arraystretch}{2.5}
\begin{tabular}{c|c|c}
\Xhline{3\arrayrulewidth} 
Simulated Models
& $\frac{\sigmamdiss}{\beta\,\sigmam}$ Range
& $\frac{\vloss}{\vs}$ Range
\\
\hline
$\vcenter{\hbox{
\shortstack{
Fixed Energy Loss, \\
Dark Fermion, Atomic
}
}}$
&
\shortstack{
$
\frac{5}{3}\times 10^{-3} - 5\times 10^{-1}
$
}
&
$
\begin{gathered}
10^{-3}\,-\, 1.5 
\end{gathered}
$
\rule[-4ex]{0pt}{0pt}
\\



\Xhline{3\arrayrulewidth} 
\end{tabular}

\caption{\justifying
Table of all simulated dissipative models and their effective parameter ranges. For all three models from Sec.~\ref{sec:dissipative_models}, 
we simulate the same set of six cross section ratio values, ${\sigmamdiss}/{\beta\sigmam}$, over the range $\order{10^{-3}}-\order{1}$. These values are similar to those in~\citet{Essig2018} which focused on the fixed energy loss model, our fiducial dissipative model. For every ${\sigmamdiss}/{\beta\sigmam}$ value, we simulate a range of cutoff velocity ratios, $\vloss/\vs$, from $10^{-3}$ to $1.5$, sampled according to where the individual cooling curves vary the most ($\vs$ is defined in Eq.~\ref{eq:vs}). 
For all simulations, we use the constant dimensionless elastic cross section $\sigmam/\sigmams=0.1$, where $\sigmams$ is defined in Eq.~\ref{eq:sigmams}, along with the conductivity constant $\beta=0.75$. In total, we run 426 fluid simulations. \href{https://github.com/sandipmroy/gravothermal_dissipative}{\faGithub} \href{https://zenodo.org/records/24326315}{\faDatabase}
}
\label{tab:params}
\vspace{-1em}
\end{table}

\section{Simulations of Gravothermal Evolution\label{sec:numerical_sim_method}}


To model the gravothermal evolution of isolated halos with weakly dissipative SIDM, we use a spherically symmetric, gravothermal fluid approximation. Specifically, we use the fluid evolution equations from~\cite{Balberg2002Self-InteractingCatastrophe,Ahn2005FormationHalos}, which have been shown to accurately model the gravothermal evolution of isolated elastic SIDM halos~\cite{Koda2011GravothermalModel}, but modify them to include dissipation as in Refs.~\cite{Essig2018,Schmidt2026CoolingHalos,Batteas2026Core-collapseHalos} (for a detailed derivation of the gravothermal fluid equations, see Refs.~\cite{Kremer2010AnGases,Ahn2005FormationHalos,Balberg2002Self-InteractingCatastrophe,Outmezguine2023}):
\begin{align}
    \pdv{M}{r} &= 4\pi r^2\rho, \label{eq:mass_from_density}\\
    \pdv{(\rho v^2)}{r} &= - \frac{G M \rho}{r^2}, \label{eq:virial_equilibrium}\\
    \frac{L}{4\pi r^2} &= - \kappa \mchi \pdv{v^2}{r},\label{eq:luminosity}\\
    \rho v^2 \left(\pdv{}{t}\right)_M \log\left(\frac{v^3}{\rho}\right) &= - \frac{1}{4\pi r^2}\pdv{L}{r} - \Lambda {\rho^2},\label{eq:sidm_entropy_equation}    
\end{align}
where $M$ is the enclosed mass, $\rho$ is the local density, $v$ is the local velocity dispersion, $L$ is the local luminosity, $\kappa$ is the thermal conductivity of the dark matter, $\mchi$ is the dark matter particle mass, $\Lambda$ is the local dissipation rate as defined in Sec.~\ref{sec:dissipative_models}, and $(\partial_t)_M$ is the Lagrangian time derivative of a spherical fluid shell of fixed mass. Other than the $\Lambda\rho^2$ term, these are the usual, elastic gravothermal fluid equations; thus, dissipative SIDM physics enters entirely through the cooling curve $\Lambda$. Eq.~\ref{eq:mass_from_density} relates the enclosed mass to the density, Eq.~\ref{eq:virial_equilibrium} imposes virialised equilibrium, Eq.~\ref{eq:luminosity} defines the luminosty, and Eq.~\ref{eq:sidm_entropy_equation} relates the rate of change of the entropy density $s = \log(v^3/\rho)$ to the luminosity. For simplicity, we assume that the dark matter is comprised of a monoatomic ideal gas with an adiabatic index of $5/3$. 

In the LMFP regime, the fluid thermal conductivity $\kappa$ can be approximated as $\kappa \mchi \sim (3a\beta/2) \rho\times (v\,\tdyn)^2 /\tscatter = (3 a \beta/2) \rho v^3 \sigmam/(4\pi G)$, where $\beta$ is an order unity dimensionless constant determined by calibration to N-body simulations and $a$ is an order unity dimensionless constant determined by the particle microphysics of the model. We use $a=2.27$, typical of hard sphere-scattering~\cite{Balberg2002Self-InteractingCatastrophe,Koda2011GravothermalModel}, and the typical calibration $\beta=0.75$ for our fluid simulations~\cite{Essig2018,Mace2024ConvergenceSimulations,Palubski2024NumericalHalos}. 

Note that there is ambiguity in the choice of $\beta$, as pointed out in Refs.~\cite{Outmezguine2023,Mace2024ConvergenceSimulations,Palubski2024NumericalHalos,Bosch2026NotCollapse}, as well as ambiguity in choosing the right empirical form of the thermal conductivity in different scattering regimes, as pointed out in Refs.~\cite{Gurian2025CoreHalos,Gurian2026GravothermalNumbers,Bosch2026NotCollapse}. For this reason, we make explicit the dependence of our analytical results with $\beta$ and we focus our analysis on the long mean free path regime, leaving an analysis of the precise, small-mean-free-path collapse phase dynamics to future work.

\begin{figure}[t!]
\centering
\includegraphics[width=0.495\textwidth]{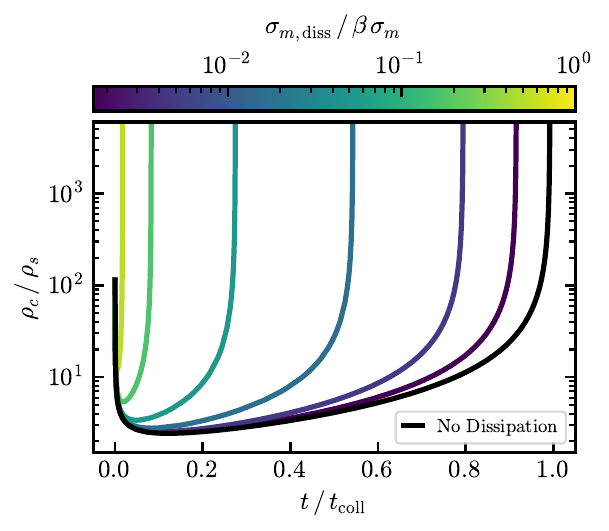}
\vspace{-2em}
\caption{\justifying
\label{fig:qualitative_dissipative_collapse} 
Fluid simulation central density evolution with time for the fixed energy loss model. All simulations use the elastic scattering cross section $\sigmam = 0.1\sigmams$ and the cutoff velocity $\vloss = 0.2\vs$, so the cutoff velocity scale is lower than the inner halo velocity during the core evolution stage. The central density $\rhoc$ is normalised by the initial NFW scale density $\rhos$, and the time is normalised by the purely elastic collapse time $\tcoll$ so the fluid simulation without dissipation collapses at $t/\tcoll = 1$, by definition. All simulations show the initial NFW inner density rapidly core, followed by a phase of gradually increasing inner densities, followed finally by a stage of rapid core collapse. Increasing the cross section ratio $\sigmamdiss/\beta\sigmam$ increases the overall dissipation rate, and thus accelerates core collapse. \href{https://github.com/sandipmroy/dissipative_sidm_analysis_scripts/blob/main/analysis_script.ipynb}{\faFileCode[regular]} \href{https://zenodo.org/records/24326315}{\faDatabase}
}
\vspace{-1em}
\end{figure}


To solve the fluid equations numerically, we use the same method as in Refs.~\cite{Pollack2015SUPERMASSIVEMATTER,Balberg2002Self-InteractingCatastrophe,Feng2021SeedingBaryons,Feng2025DarkDots,Zhong2023TheHaloes,Essig2018,Outmezguine2023,Nishikawa2020AcceleratedHalos}. We use the dimensionful reference quantities in Sec.~\ref{sec:reference_quantities} to make the fluid equations in dimensionless, which we then solve numerically in the small-timestep limit where the equations can be linearized. To do this, we use the code developed in Refs.~\cite{Feng2025DarkDots,Zhong2023TheHaloes} but modify it to include dissipation. We make our simulation code and simulation outputs publicly available on \href{https://github.com/sandipmroy/gravothermal_dissipative}{\texttt{GitHub}~\faGithub} and \href{https://zenodo.org/records/24326315}{\texttt{Zenodo}~\aiZenodoSquare} and provide further details in App.~\ref{sec:dimensionless_fluid_eqs_for_numerics}. We also note that there are new codes which use spherically-symmetric N-body-like approaches to solve the same set of equations~\cite{Kamionkowski2026NumericalMatter,Kamionkowski2026EvolutionPhysics,Blaff2021SPHerical:Models} as well as general, fully three-dimensional N-body simulation methods~\cite{Schmidt2026CoolingHalos}.

We simulate the gravothermal evolution of halos with a variety of weakly dissipative models in order to explore the relation of the cooling curves of each model to the core evolution and collapse processes. For each of the three models described in Sec.~\ref{sec:dissipative_models}, we vary over the same cross section parameter values $\sigmamdiss/\beta\sigmam$ for each model as well as a range of $\vloss/\vs$ values. We pick the $\sigmamdiss/\beta\sigmam$ to overlap with those of~\citet{Essig2018} so we can verify our fiducial simulation results directly. All simulations assume a dimensionless elastic cross section per mass of $\sigmam/\sigmams=0.1$ and a conductivity calibration parameter $\beta=0.75$. We will show that the relevant parameter governing the gravothermal evolution of dissipative halos is $\sigmamdiss/\beta\sigmam$; in addition, as mentioned above, we do not assume a specific relation between $\sigmamdiss$ and $\sigmam$ determined by underlying microphysics. Thus, our results can be interpreted in terms of different elastic SIDM cross sections $\sigmam$. All the parameter combinations simulated are shown in Tab.~\ref{tab:params} and amount to 426 total simulations.

We demonstrate in Fig.~\ref{fig:qualitative_dissipative_collapse} for the fixed energy loss model that even weak dissipation can accelerate core collapse by orders of magnitude, in agreement with Refs.~\cite{Essig2018,Batteas2026Core-collapseHalos}. We display the results of models with $\vloss/\vs \approx 0.2$ so that the cooling curves are not exponentially suppressed at the halo scales simulated. Increasing the cross section ratio $\sigmamdiss/\beta\sigmam$ decreases the collapse timescale compared to the non-dissipative model. This is expected as increasing $\sigmamdiss$ increases the frequency of dissipative interactions, resulting in greater overall dissipation. This then accelerates core collapse compared to the purely elastic scenario. The same trend holds for the dark fermion and atomic models as we will demonstrate in Sec.~\ref{sec:effective_model}. 


We note that our simulated collapse dynamics for the fixed energy loss model agree well with those of \citet{Essig2018}. This is reasonable given that we simulate the same dissipative model with common gravothermal simulation methods. The next step is to predict the dissipative collapse timescale for arbitrary dissipative models. For the fixed energy loss model, \citet{Essig2018} provides an empirical fit to the low-cutoff-velocity parameter space while \citet{Batteas2026Core-collapseHalos} extends this by developing a seven-parameter phenomenological, numerically iterative approximation which captures the collapse dynamics of velocity-dependent elastic and inelastic scattering. We build on these works in Sec.~\ref{sec:effective_model} by developing a physically-motivated effective model of the core collapse timescale for arbitrary cooling curve shapes. Our prescription uses two parameters calibrated to purely elastic simulations and only two additional parameters calibrated to dissipative simulations. We demonstrate that our results reproduce the fixed energy loss collapse times in the weakly dissipative regime, in agreement with Refs.~\cite{Essig2018,Batteas2026Core-collapseHalos}, and generalize to qualitatively different cooling curves without any recalibration.


\section{\label{sec:effective_model}An Effective Model for Core Collapse with Dissipation}

\newcommand{\xstar}{x_*}

\subsection{Formula for Dissipative Core Collapse Timescale}

To derive the core collapse timescale for weakly dissipative SIDM models, we adopt the self-similar form from Refs.~\cite{Lynden-Bell1980OnCatastrophe,Balberg2002Self-InteractingCatastrophe} such that all physical quantities in the fluid equations (Eqs.~\ref{eq:mass_from_density}--\ref{eq:sidm_entropy_equation}) can be written $x(r,t)=\xstar(\rstar)\,x_c(t)$, where $\xstar(\rstar)$ is dimensionless and time-independent, and $x_c(t)$ is dimensionful and time-dependent. We then approximate the inner core halo densities and velocity dispersions during the core evolution phase as homogeneous, i.e., $\rho(r<\rc) \approx \rhoc$ and $v(r<\rc) \approx \vc$, so $\Lambda(r<\rc) \approx \Lambdac$. Integrating over the central core region in Eq.~\ref{eq:sidm_entropy_equation} gives the following:
\begin{align}
    \frac{\Mc}{3}\vc^2 \pdv{}{t} \log\left(\frac{\vc^3}{\rhoc}\right) &\approx - L(\rc) - \frac{4}{3}\pi \rc^3\Lambda_c {\rhoc^2}\notag \\
    &\approx - \Alum \Lc\left(1 + \frac{4\pi \rc^3\Lambda_c \rhoc^2}{3\Alum \Lc}\right)\label{eq:integrated_entropy_evolution_with_dissipation},
\end{align}
where we assume that $L(\rc) \approx \Alum \Lc$ with $\Alum$ as a dimensionless constant, and we define $\Mc=4\pi \rc^3\rhoc$, $\Lc = \frac{3}{2}a\beta\frac{\Mc\vc^2}{\tscattercore}$, and $\tscattercore= 1/\rhoc \sigmam \vc$.\footnote{The reason for this $\Mc$ definition is that it allows us to simplify Eq.~\ref{eq:mass_from_density} succinctly in its starred form to $\partial_{\rstar}\Mstar = \rstar^2\rhostar$.} We denote the ratio of the dissipation rate over the luminosity in Eq.~\ref{eq:integrated_entropy_evolution_with_dissipation} as $\etac$:
\begin{align}
    \etac &= \frac{\frac{4}{3}\pi\rc^3\Lambdac {\rhoc^2}}{\Alum \Lc} = \frac{8}{9a\sqrt{\pi}}\frac{1}{\Alum}\left(\frac{\sigmamdiss}{\beta\, \sigmam}\right) g\left(\frac{\vc}{\vloss}\right)\,,\label{eq:etacdefinition}
\end{align}
where $g(\vc/\vloss)$ corresponds to the dimensionless, velocity-dependent function in the cooling curve in Eq.~\ref{eq:parametrised_cooling_curve_eq}. Thus, $\etac$ denotes the relative ``strength" of the energy transfer between dissipation and elastic scattering luminosity. It is highly model-dependent because different cooling curves will have different functional forms for $g(\vc/\vloss)$. 

\begin{table*}[t!]
\small
\begin{center}
\renewcommand{\arraystretch}{1.5}
\vspace{0.5em}
\begin{tabular}{cc>{\centering\arraybackslash}p{0.3\textwidth}>{\centering\arraybackslash}p{0.47\textwidth}}
  \Xhline{3\arrayrulewidth} 
 Parameter & Value & Calibration Simulation Physics & Physical Interpretation of Parameter\\
\cline{1-4}
 $\vc(0)/\Vmax$ & $\approx 0.645$ & Purely elastic SIDM & Central, core velocity dispersion immediately after the initial coring phase \\
 $\gamma$ & $\approx 2.2$ & Purely elastic SIDM & Self-similar power law scaling index for core quantities during the core evolution phase (Apps.~\ref{sec:self_similar_scaling} \& \ref{sec:gamma_p_calibration})\\
 $\Alum$ & $\approx 2.32\times 10^{-3}$ & Fixed energy loss dissipation & Dimensionless normalization of luminosity evaluated at the core radius\\
 $p$ & $\approx 0.28$ & Fixed energy loss dissipation &{Power-law scaling of scattering timescales between dissipative and elastic scenarios after coring (App.~\ref{sec:gamma_p_calibration})}\\
  \Xhline{3\arrayrulewidth}
\end{tabular}
\end{center}
\vspace{-1.5em}
\caption{\justifying\label{tab:numerical_fit_params}
The four numerically calibrated fit parameter values in the theoretical collapse time equation (Eq.~\ref{eq:dissipative_collapse_ratio_integral}). Two of the parameters, $\vc(0)$ (the initial inner velocity after the coring phase) and $\gamma$ (the self-similar scaling index between core quantities in Eq.~\ref{eq:dissipative_collapse_ratio_integral}), are calibrated to purely elastic simulations and are unrelated to dissipation. The other two parameters, $\Alum$ (the core luminosity constant in Eq.~\ref{eq:integrated_entropy_evolution_with_dissipation}) and $p$ (the initial scattering time index in Eq.~\ref{eq:initialcorescattertimescalefunction}), are numerically calibrated to fluid simulations of the fiducial fixed energy loss model. These parameter choices generalize to other qualitatively different cooling curves. 
} \vspace{-1.5em}
\end{table*}

Self-similarity in the physical halo quantities results in scaling relations between the core velocity $\vc$, core density $\rhoc$, luminosity $\Lc$, and mass $\Mc$, which we outline in App.~\ref{sec:self_similar_scaling}. Using these scaling relations, we can rewrite Eq.~\ref{eq:integrated_entropy_evolution_with_dissipation} entirely in terms of a single variable $\vc$. Defining the collapse time as the time when the core velocity $\vc$ diverges to infinity, we can integrate from $\vc = \vc(0)$ to $\vc=\infty$, i.e., from the end of core formation to the end of core collapse. Following this procedure, we obtain the following ratio $\xi$ defined as the ratio of dissipative collapse timescale  $\tcolldiss$ to non-dissipative, i.e., purely elastic collapse time $\tcoll$:\footnote{This approach neglects the time taken to form a core from the NFW initial state. This process is rapid enough that our collapse timescale will not appreciably depend on the initial coring time.}
\begin{widetext}
\begin{align}
\xi\left(\frac{\sigmamdiss}{\beta\sigmam},\frac{\vc(0)}{\vloss}\right) = \frac{\tcolldiss}{\tcoll} &\approx \left(\frac{3\gamma-2}{\gamma-2}\right)\left(\frac{\tscattercorediss(0)}{\tscattercore(0)}\right)\,\int_1^\infty d\vctwiddle \, \frac{\vctwiddle^{-\frac{4(\gamma-1)}{(\gamma-2)}}}{\left[1 + \etac\left(\frac{\sigmamdiss}{\beta\sigmam},\frac{\vc(0)}{\vloss}\vctwiddle\right)\right]}\label{eq:dissipative_collapse_ratio_integral}
\end{align}
\end{widetext}
where $\gamma$ is a power law index determined by the self-similar scaling relations, $\vctwiddle$ is the ratio of the core velocity to its inital value after core formation (i.e., $\vctwiddle = \vc/\vc(0)$), and $\tscattercore(0)=1/\rhoc(0)\,\sigmam\,\vc(0)$ is the elastic scattering timescale in the core at end of the coring phase. The reason for the distinction between $\tscattercore$ and $\tscattercorediss$ is that dissipation can reduce the inner velocity dispersion more rapidly than purely elastic scattering, reducing the thermal conductivity more quickly and accelerating the coring phase. This results in a greater beginning core density as the large initial NFW density is not allowed as much time to core to lower central densities. This process is detailed in Refs.~\cite{Schmidt2026CoolingHalos,Batteas2026Core-collapseHalos}. To capture this effect, we find that the following functional form provides a reasonable fit to the numerical simulations with weak dissipation at the beginning of the core evolution stage:
\begin{align}
    \frac{\tscattercorediss(0)}{\tscattercore(0)} \approx \left[1 + \etac\left(\frac{\sigmamdiss}{\beta\sigmam},\frac{\vc(0)}{\vloss}\right)\right]^{-p}\,,\label{eq:initialcorescattertimescalefunction}
\end{align}
where $p$ is the dimensionless initial scattering time index. Note that the functional form of Eq.~\ref{eq:initialcorescattertimescalefunction} will break down for sufficiently high dissipation rates which will cause coring to occur at greater central densities and thus decrease this ratio more than this fit. However, we still use this functional form because this breakdown occurs near the regime of moderate-to-strong dissipation for which our theoretical assumptions may no longer hold. 
See App.~\ref{sec:gamma_p_calibration} for more details.

In the limit of zero dissipation, the term $\etac$ goes to zero. As a result, the core scattering timescale ratios are equal, $\tscattercorediss(0) = \tscattercore(0)$, and the integral in Eq.~\ref{eq:dissipative_collapse_ratio_integral} evaluates to $(\gamma-2)/(3\gamma-2)$, exactly cancelling the prefactor. Thus, in the limit of zero dissipation, we recover the correct elastic SIDM core collapse limit $\xi=1$. Via a similar argument, adding dissipation via positive, non-zero $\etac$ will necessarily decrease the collapse time ratio $\xi$. This is because $\etac$ is in the denominator of the integral and the initial scattering time ratio $\tscattercorediss(0)/\tscattercore(0)$ will also be lowered. Thus, for non-zero dissipation rates, the collapse time ratio will necessarily be less than unity. 

In order for dissipation to accelerate core collapse appreciably, the dissipation to luminosity ratio $\etac$ must be large at the typical velocity scales of the halo as it evolves during the core evolution phase. We will show that this corresponds to central halo velocities of $\vc \gtrsim 0.6\Vmax$. If this condition is not met, dissipation does not significantly reduce core collapse timescales.

\begin{figure*}[t!]
\includegraphics[width=1.0\textwidth]{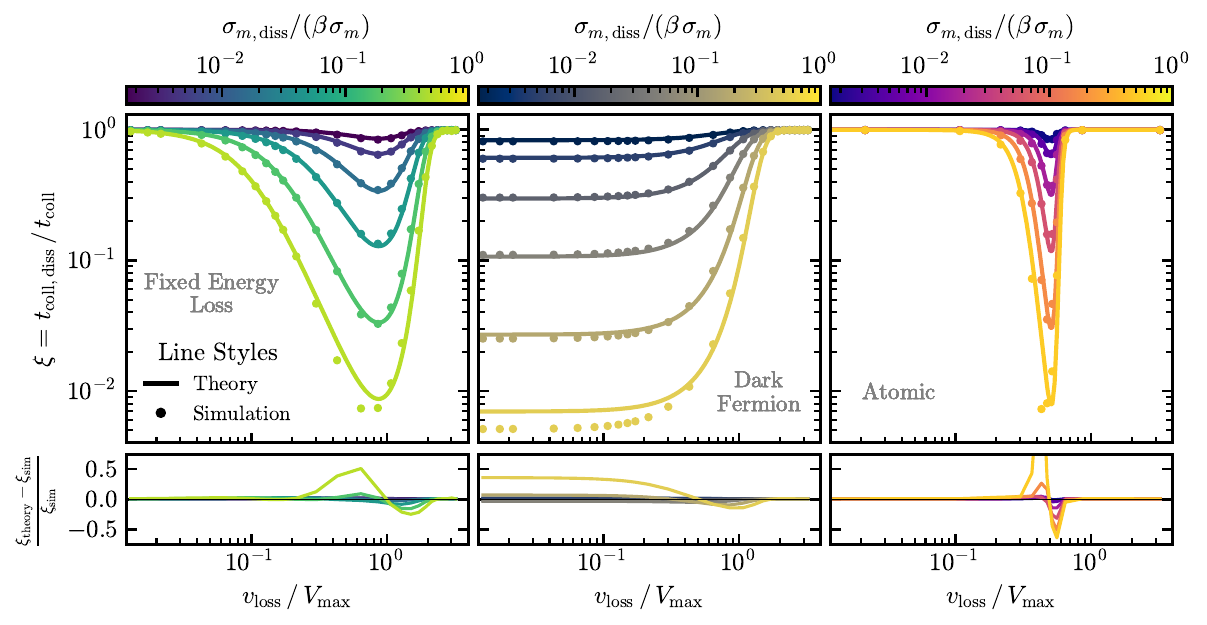}
\vspace{-2em}
\caption{\justifying
\label{fig:collapse_times_calibration} \emph{Upper row}: The simulated and calibrated theoretical collapse time ratios $\xi=\tcolldiss/\tcoll$ between the purely elastic SIDM collapse times $\tcoll$ and the dissipative collapse times $\tcolldiss$. Dots represent individual simulations while the solid lines represent the predictions of our calibrated theoretical framework.  \emph{Lower row}: The residual error between the calibrated theoretical ratios and the simulated ratios. We calibrate our theoretical model to the fixed energy loss and test the model on the dark fermion and atomic simulations. Overall, the theoretical ratios and the numerically simulated ratios agree to within $\sim 20\%$ for the vast majority of simulations, and the agreement generalizes to qualitatively different cooling curve shapes without any recalibration. The simulations for which the discrepancy becomes $\sim \order{1}$ are a collection of the simulations with the greatest $\sigmamdiss/\beta\sigmam$ ratios, which are the edge of the weakly dissipative parameter space where our framework begins to break down, i.e., $\sigmamdiss/\beta\sigmam \sim \order{1}$. \href{https://github.com/sandipmroy/dissipative_sidm_analysis_scripts/blob/main/analysis_script.ipynb}{\faFileCode[regular]} \href{https://zenodo.org/records/24326315}{\faDatabase}
}
\vspace{-1em}
\end{figure*}

\subsection{Calibrating the Collapse Time Ratio Numerically}

Eq.~\ref{eq:dissipative_collapse_ratio_integral} describes the collapse time ratio between dissipative SIDM and purely elastic SIDM, but there are four parameters that are not fully determined by the choice of dissipative particle microphysics. These are the self-similar power law index $\gamma$, the initial core velocity $\vc(0)$, the initial scattering time index $p$, and the core luminosity normalisation $\Alum$. All the parameters and their approximate fit values are shown in Tab.~\ref{tab:numerical_fit_params}.

The first two parameters are entirely independent of dissipative physics and are calibrated to purely elastic SIDM simulations. We determine the index $\gamma$ by fitting a power law to the expected, self-similar relationship between the central core density $\rhoc$ and the central core velocity $\vc$ during the core evolution phase. Self-similarity results in the scaling relation $\rhoc\propto\vc^{2\gamma/(\gamma-2)}$ which we describe in App.~\ref{sec:sidm_core_collapse_derivation}. We find a best-fit value of $\gamma = 2.2$ which agrees with the previously derived literature values $\gamma=2.19$ and $2.22$ in Refs.~\cite{Balberg2002Self-InteractingCatastrophe,Koda2011GravothermalModel}. Similarly, the initial core velocity at the start of the core evolution phase, $\vc(0)$, is calibrated to elastic SIDM simulations which we find to be $\vc(0) \approx 0.3\vs \approx 0.645 \Vmax$, in good agreement with Refs.~\cite{Outmezguine2023,Batteas2026Core-collapseHalos}. In the weakly dissipative regime, these two parameters are not appreciably altered by dissipative physics, so we simply use the best-fit values above in our dissipative model. 



The final two parameters, $\Alum$ and $p$, are calibrated simultaneously to our fiducial fixed energy loss simulations. $\Alum$ is the effective normalization of the halo luminosity evaluated at the core radius $\rc$, while $p$ is the power law index of our initial scattering time ratio ansatz in Eq.~\ref{eq:initialcorescattertimescalefunction}. The parameter $p$ depends on dissipation because the core density and velocity dispersion after the coring phase is determined by the timescale of core formation, which can be shortened by dissipation as shown in Refs.~\cite{Schmidt2026CoolingHalos,Batteas2026Core-collapseHalos}. Likewise, dissipation affects the parameter $\Alum$ by subtly altering the effective luminosity near the core boundary compared to purely elastic evolution. 

We calibrate both parameters $p$ and $\Alum$ to simulations of the fixed energy loss model. Specifically, we use the simulated core scattering timescale ratios $\tscattercorediss(0)/\tscattercore(0)$ immediately after the initial coring phase, as well as the simulated collapse time ratios $\xi$. The scattering timescale ratios most strongly constrains the power law parameter $p$ while the collapse time ratios most strongly constrain $\Alum$, although both quantities require us to specify $p$ and $\Alum$. Doing so, we find reasonable fit values of $p\approx 0.28$ and $\Alum\approx 2.32\times 10^{-3}$. The fit to the scattering timescale ratios is shown in the left panel of Fig.~\ref{fig:collapse_times_calibration} while the fit to the core scattering time ratios is shown in App.~\ref{sec:gamma_p_calibration}. Note that our derived value for $\Alum$ is of comparable order of magnitude to equivalent quantities found in previous elastic SIDM studies~\cite{Balberg2002Self-InteractingCatastrophe,Koda2011GravothermalModel} but differ by $\order{1}$ factors. See App.~\ref{sec:gamma_p_calibration} for a more detailed comparison.

\begin{figure*}[t!]
\includegraphics[width=1.0\textwidth]{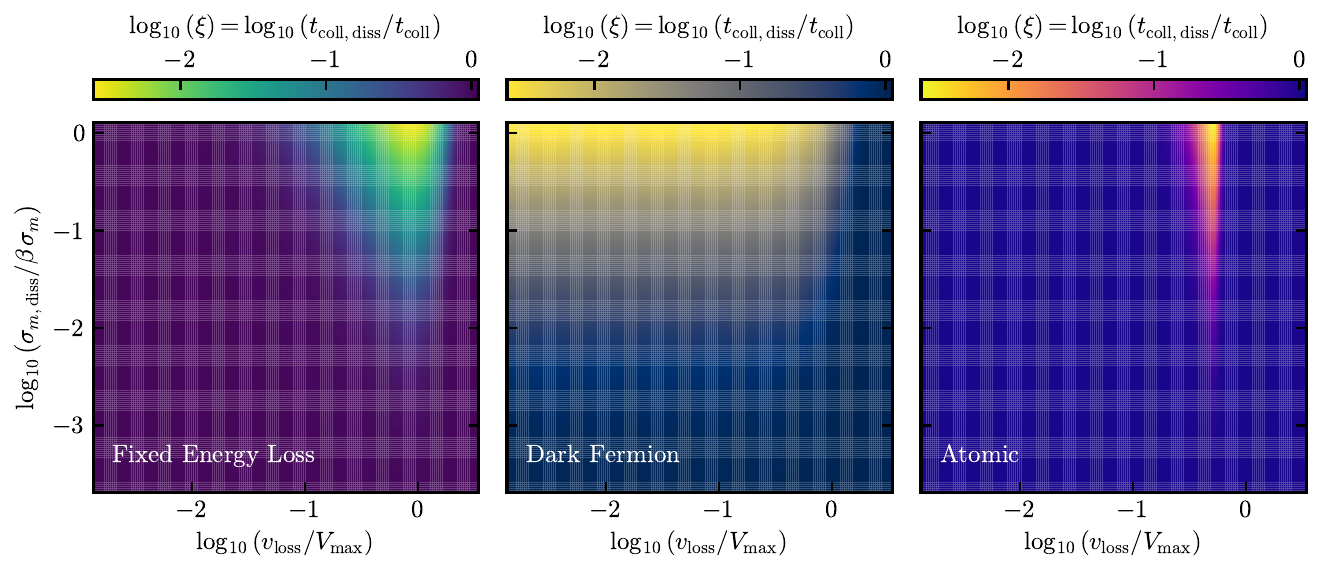}
\vspace{-2em}
\caption{\justifying
\label{fig:collapse_times_heatmap} The theoretical collapse time ratios for all three models, displayed over several orders of magnitude in cutoff velocity ratio, $\vloss/\Vmax$, and dissipative-to-elastic cross section ratio, $\sigmamdiss/\beta\sigmam$ (where $\beta$ is the fluid conductivity calibration). The differences in cooling curve shapes are apparent as each model has a uniquely shaped region of efficient cooling and accelerated gravothermal collapse. For the fixed energy loss and atomic models, there is a wedge in the parameter space of large $\sigmamdiss/\beta\sigmam$ and moderate cutoff velocity $\vloss \lesssim \Vmax$ where dissipation accelerates core collapse; the wedge is narrower for the atomic model because of the narrow collisional peak in its cooling curve. For the dark fermion model, lowering $\vloss$ only decreases the cooling curve cutoff velocity without affecting the high-velocity asymptotic rate, so reducing $\vloss$ significantly below $\Vmax$ does not alter halo evolution, resulting in a constant, horizontal contour at low $\vloss$ for fixed $\sigmamdiss/\beta\sigmam$. Thus, different cooling curves result in unique collapse time ratios, even when expressed in the same effective parameter space. \href{https://github.com/sandipmroy/dissipative_sidm_analysis_scripts/blob/main/dissipative_sashimi_analysis.ipynb}{\faFileCode[regular]}
}
\vspace{-1em}
\end{figure*}

\subsection{Comparison Between Theoretical Predictions and Simulation Results\label{sec:effective_model_vs_sims}}

We display the agreement between our effective collapse time ratio model and the fiducial fixed energy loss fluid simulations in the left-most panel of Fig.~\ref{fig:collapse_times_calibration}. The simulated collapse times for the fixed energy loss models agree precisely with the results of \citet{Essig2018} and thus form the basis of the calibration and testing of our theoretical framework. For the vast majority of the parameter space, we find good agreement between the calibrated theoretical ratio and the simulated ratio, with residual errors of $\lesssim 20\%$ across almost two orders of magnitude in collapse time ratios. The largest differences between the fit and the simulated collapse time ratio, with residual errors of $\lesssim 50\%$, occur for the parameters with the greatest dissipation rates, i.e., the largest $\sigmamdiss/\beta\sigmam$ and $\vloss \approx \Vmax$. Here, we reach $\sigmamdiss/\beta\sigmam \approx 1$ and thus approach the boundary of the weakly dissipative regime. Near this boundary, our calibrated fits overestimate the collapse time ratio and thus underestimate the core collapse acceleration caused by dissipation. This is because Eq.~\ref{eq:initialcorescattertimescalefunction} over-predicts the initial scattering time ratio, overpredicting the collapse time ratio.

Since our theoretical predictions depend only on the cooling curve and is not calculated for any specific dissipative model, we also test our calibrated fit on different dissipative models by using the same fit parameters in Tab.~\ref{tab:numerical_fit_params} but replace the cooling curve in Eq.~\ref{eq:dissipative_collapse_ratio_integral} with those of the two other dissipative models in Sec.~\ref{sec:dissipative_models}. Capturing the underlying dissipative physics driving the acceleration of core collapse requires that the same functional form must work for other dissipative models with qualitatively different cooling curve shapes. Indeed, it does. 

In the central and right-most panels of Fig.~\ref{fig:collapse_times_calibration}, the dark fermion and atomic model ratios have very different dependencies on $\vloss/\vs$ because of their cutoff slopes and their high-$v$ cooling curve asymptotics, which we will explore in Sec.~\ref{sec:param_space_scan}. However, the same theoretical framework provides a similarly good fit to the simulation data, with residuals of $\lesssim 50\%$ over all simulations without any recalibration of the fit parameters.

The only region where the collapse time ratio residuals become $\gtrsim 20\%$ is for the largest $\sigmamdiss/\beta\sigmam$ values which approach the boundary of the moderately dissipative regime at the right velocity scales. Here, similar to the fixed energy loss model, the fit curves overestimate the dissipative collapse time ratio, thereby underestimating the acceleration of core collapse caused by dissipation. For the dark fermion model, this occurs over the entire range of $\vloss /\Vmax \lesssim 1$ while the same discrepancy occurs for the atomic model over a much narrower range of $\vloss/\Vmax \sim 0.5$. This discrepancy occurs because Eq.~\ref{eq:initialcorescattertimescalefunction} over-predicts the initial scattering timescale near the moderatively dissipative regime. This makes our theoretical predictions  conservative, in the sense that they slightly over-predict core collapse timescales.

Overall, the goodness of our theoretical predictions across all dissipative parameters and cooling curve shapes demonstrates that our framework is capturing the underlying dissipative physics that impacts core collapse. 
The key input to the theoretical fit is the cooling curve, and thus the cooling curve is fundamentally what drives the acceleration of core collapse in these systems.

\subsection{Parameter Space Scan\label{sec:param_space_scan}}

The core collapse timescale ratio $\xi= \tcolldiss/\tcoll$ is a function of the ratio of initial core velocity and cutoff velocity, $\vc(0)/\vloss$, as well as the cross section ratio, ${\sigmamdiss}/{\beta\sigmam}$. The ratio $\xi$ is also implicitly dependent on the fixed, numerically calibrated parameters $p$, and $\Alum$, as well as the velocity dependence of the dissipative model cooling curve, specified by $g(v/\vloss)$. Each dissipative model will therefore demonstrate different $\xi$ dependencies with respect to the effective parameters $\vc(0)/\vloss$ and $\sigmamdiss/\beta\sigmam$ based on its cooling curve. 

In Fig.~\ref{fig:collapse_times_heatmap}, we plot the collapse timescale ratio $\xi$ across the two-dimensional effective parameter space of cross section ratio $\sigmamdiss/\beta\sigmam$ and cutoff velocity ratio $\vloss/\Vmax$, where we convert $\vloss/\vc(0)$ to $\vloss/\Vmax$ using the relation $\vc(0) = 0.3\vs\approx 0.645 \Vmax$. Note that we do not vary the cross section ratio above unity since, for certain $\vloss/\Vmax$ values, these models would no longer be weakly dissipative. 

All three models in Fig.~\ref{fig:collapse_times_heatmap} display broadly the same trend at high cutoff velocity ratios $\vloss/\Vmax \gg 1$. At high cutoff velocities, halo virial temperatures are not high enough to generate appreciable dissipation as the cooling curves at low $v/\vloss$ are exponentially suppressed. Thus, all model display a sharp increase in collapse time ratio $\xi$ at sufficiently large $\vloss/\Vmax$, and the collapse time ratio becomes approximately unity. In other words, when $\vloss \gtrsim \Vmax$, dissipation is inefficient for all three models over the range of velocities probed within a halo, and so the core collapse dynamics with dissipation are unchanged compared to the purely elastic dynamics.

Another similarity amongst all three models is that, for sufficiently low dissipative cross section ratio $\sigmamdiss/\beta\sigma$, the collapse timescale ratio becomes order unity and the collapse dynamics with dissipation become equivalent to purely elastic dynamics. The reason is that sufficiently low dissipative cross sections $\sigmamdiss$ imply inefficient dissipation as the cooling curve heights are low. Therefore, regardless of the halo velocities and cutoff velocities, dissipation is simply not efficient enough to appreciably accelerate core collapse. 

Differences in the cooling curves and microphysical dissipative physics become apparent in the regime of low cutoff velocities ($\vloss \lesssim \Vmax$) and appreciable dissipative cross section ratios ($\sigmamdiss/\beta \sigmam\gtrsim 10^{-3}$). In this regime, the characteristic halo velocities are greater than the exponential cutoff region of the cooling curves. However, the asymptotic differences in the cooling curve shapes become apparent. 

For the fixed energy loss and atomic models, respectively visualised in the left and right panels of Fig.~\ref{fig:collapse_times_heatmap}, reducing $\vloss/\Vmax$ increases the collapse time ratio. The reason is that the cutoff velocity scale for both models is proportional to the energy lost per dissipative interaction, and thus the overall normalisation of the cooling curve reduces with lower $\vloss$. Less efficient dissipation results in collapse timescale ratios of order unity. The difference between the fixed energy loss and atomic models is that the atomic model's cooling curve has a narrow peak caused by collisional processes, after which the collisional dissipation rates decline and the asymptotic bremsstrahlung rate dominates at high velocities with a scaling of $\Lambda \propto v$. The fixed energy loss model does not have this peak, so its cooling curve gradually transitions into the $\Lambda\propto v$ asymptotic rate. This gives the atomic model a narrower ``wedge''-shaped region of the parameter space where core collapse is accelerated, compared to that of the fixed energy loss model. 

Meanwhile, the dark fermion model has qualitatively different asymptotic scaling at high velocities $\Vmax \gg \vloss$ compared to the other models. Firstly, the microphysical scale that determines the cutoff velocity $\vloss$ can be decoupled from the energy lost per dissipative interaction. 
Thus, the asymptotic, high-velocity dark fermion dissipation rate, $\Lambda\propto v^3$, does not change with varying $\vloss$ at the typical halo velocity scales if $\vloss \ll \Vmax$; instead, only the cutoff temperature varies, resulting in a flat contour of collapse time ratio $\xi$ with decreasing $\vloss/\Vmax$. 

Because the cooling curves of all three models have different shapes, the acceleration of core collapse as a function of effective parameters $\sigmamdiss/\beta\sigmam$ and $\vloss/\Vmax$ is qualitatively different in each case. What \emph{is} fundamental is that the cooling curve sets the core collapse timescale, and the underlying microphysics matters only insofar as it determines the cooling curve. In addition, the effective parameters in our theoretical framework simply act to capture the salient features of the cooling curve for core collapse in dissipative SIDM models. 
Thus, the cooling curve is what fundamentally determines whether dissipation appreciably accelerates core collapse or not.

\begin{figure*}[t!]
\includegraphics[width=1.0\textwidth]{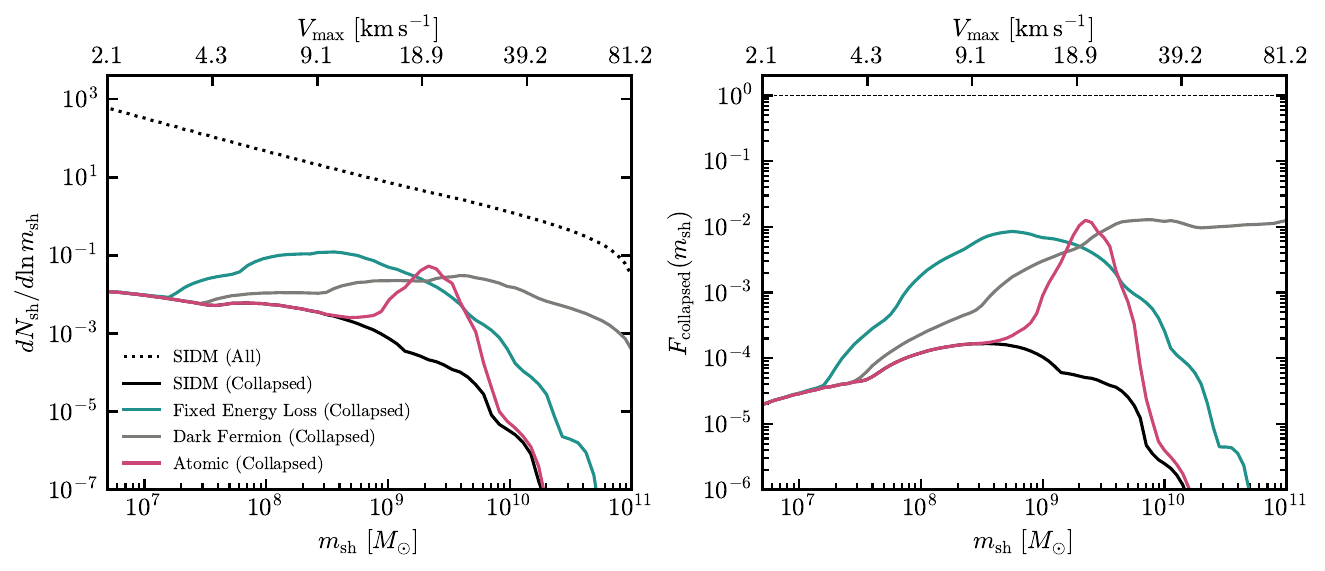}
\vspace{-2em}
\caption{\justifying
\label{fig:collapse_fraction_across_models} \emph{Left panel}: Semi-analytic subhalo mass functions around a Milky Way-mass halo for elastic and dissipative SIDM. All models include elastic scattering with cross section parameters $\sigmamnought=5\cmsquarepergram$ and $w=100 \kms$ (see Eq.~\ref{eq:sidm_cross_section}). The curves labeled ``SIDM" are purely elastic, while the other three colored curves include dissipative physics with parameters $\sigmamdiss = 0.045 \cmsquarepergram$ and $\vloss = 20 \kms$. The dotted line represents the total subhalo mass function while the solid lines represent the subhalos with ages greater than their collapse times. \emph{Right panel}: The fraction of collapsed subhalos to total subhalos, $\Fcoll$, as a function of subhalo mass, $\msh$. Adding dissipation to the elastic SIDM model increases the collapse fraction because dissipation accelerates core collapse. Larger values of the instantaneous subhalo mass $\msh$ imply larger $\Vmax$, so enhanced $\Fcoll$ at greater $\msh$ values requires that the cooling is efficient at lower $\vloss/\Vmax$ values. The shapes of the dissipative enhancements in $\Fcoll$ directly follows the expected reduction in collapse time in Fig.~\ref{fig:collapse_times_heatmap}. Specifically, the atomic model shows a narrow enhancement in $\Fcoll$ while the fixed energy loss model shows a broader enhancement. The dark fermion model shows a flat, enhanced $\Fcoll$ distribution at high $\msh$, equivalent to the flat $\tcolldiss/\tcoll$ contours in Fig.~\ref{fig:collapse_times_heatmap} at low $\vloss/\Vmax$. Each dissipative model has a different cooling curve and thus a different mass dependence of $\Fcoll$. \href{https://github.com/sandipmroy/dissipative_sidm_analysis_scripts/blob/main/dissipative_sashimi_analysis.ipynb}{\faFileCode[regular]}
}
\vspace{-1em}
\end{figure*}

\section{Astrophysical Implications on the Core Collapse Fraction\label{sec:astro_implications}}


In the absence of exact knowledge of the particle microphysics and detectable couplings to the Standard Model, we must infer dissipative dark matter physics from astrophysical observations. As we have shown, the cooling curve contains the essential dissipative physics for halo evolution, and one of the key effects of dissipation is the acceleration of core collapse compared to purely elastic SIDM. Thus, observations of core collapsed objects is a natural observable that will allow us to probe dissipative physics.

\begin{figure*}[t!]
\includegraphics[width=0.49\textwidth]{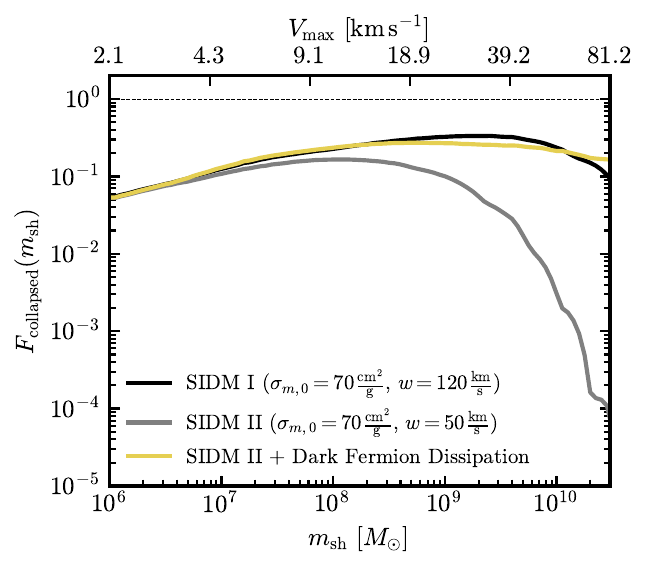}
\includegraphics[width=0.49\textwidth]{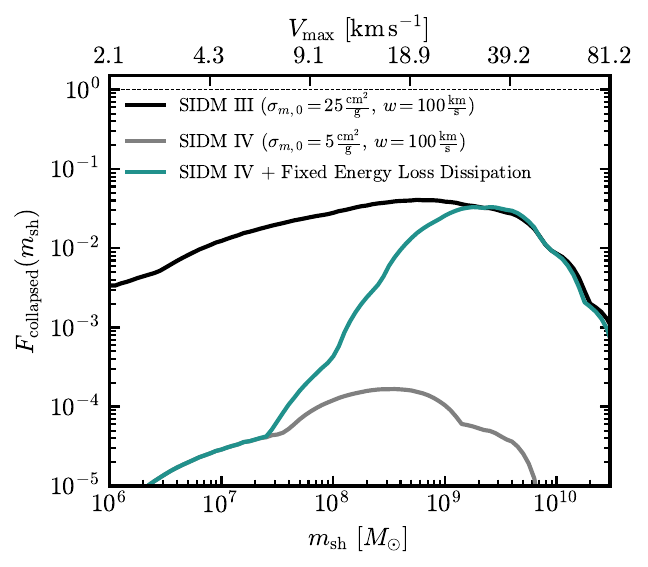}
\vspace{-0.5em}
\caption{\justifying
\label{fig:dissipative_sashimi_degeneracy} \emph{Left panel}: Core collapse fraction for subhalos around a Milky Way-mass host. The black and gray lines represent purely elastic models SIDM I and II with identical $\sigmamnought = 70\cmsquarepergram$ values but $w=120\kms$ and $w=50\kms$ respectively. The yellow curve represents the SIDM II model but with the dark fermion cooling curve and effective parameters $\sigmamdiss=0.12\cmsquarepergram$ and $\vloss=5\kms$. This dissipative model is able to approximate the black curve at high subhalo masses $ 10^7\msun \lesssim \msh \lesssim 2\times10^{10}\msun$. \emph{Right panel}: Same as left panel but the black and gray curves represent different elastic models, SIDM III and IV, with identical $w=100\kms$ values but different cross sections, $\sigmamnought=25\cmsquarepergram$ and $\sigmamnought=5\cmsquarepergram$ respectively. The teal curve represents SIDM IV along with the fixed energy loss cooling curve and effective parameters $\sigmamdiss=0.07\cmsquarepergram$ and $\vloss=27.5\kms$. This dissipative model is able to reproduce similar collapse fractions to the black curve at high subhalo masses $\msh\gtrsim 2\times 10^9\msun$. Thus, in terms of the collapse fraction, dissipation is able to mimic changes to the parameters of purely elastic SIDM models over finite mass ranges. \href{https://github.com/sandipmroy/dissipative_sidm_analysis_scripts/blob/main/dissipative_sashimi_analysis.ipynb}{\faFileCode[regular]}
}
\vspace{-1em}
\end{figure*}

To test the effects of dissipation on core collapsed objects, we can approximate the distribution of collapsed subhalos around Milky Way-mass hosts using semi-analytic methods combined with our dissipative collapse time formalism. Specifically, we use the semi-analytic \texttt{SASHIMI-SIDM} model developed in Refs.~\cite{Hiroshima2018ModelingBoost,Dekker2022WarmModeling,Ando2025SASHIMI-SIDM:Scales}. This model combines the extended Press-Schecter (ePS) formalism~\cite{Press1974FORMATIONCONDENSATION,Bond1991ExcursionFluctuations} with analytic subhalo mass evolution physics to calculate the subhalo mass function $d\Nsh/d\ln\msh$. Each subhalo is assigned a formation redshift $\zform$ and an accretion redshift $\zaccretion$. The halo mass and profile are evolved from $\zform$ to $z=0$, including analytic mass growth between $\zform$ and $\zaccretion$, and analytic tidal stripping after $\zaccretion$. Each subhalo in the generated catalog includes the lookback time since initial subhalo formation $\tlookback(\zform)$, which is estimated from the mass and redshift of the subhalo at accretion, as well as a probability weight based on the ePS abundance.

\citet{Ando2025SASHIMI-SIDM:Scales} modifies this method to incorporate the expected change in inner density due to velocity-dependent elastic self-interactions via a parametric model developed in Refs.~\cite{Yang2024AHalos,Yang2025TestingSimulations}. \texttt{SASHIMI-SIDM} also calculates the elastic core collapse timescale of each subhalo, $\tcoll$, based on the thermally averaged effective cross section $\sigmameff(\Vmax(z))$ as defined in \cite{Yang2022GravothermalScattering,Yang:2022zkd}.\footnote{Note that the velocity dependence of the elastic cross section is assumed to be the same as in Eq.~\ref{eq:sidm_cross_section}.} At $z=0$, the ratio $\tlookback(\zform)/\tcoll(z)$ is used to classify subhalos as collapsed if the ratio is greater than unity, i.e., $\tlookback(\zform)\geq\tcoll(z=0)$, following the same procedure used in \citet{Ando2025SASHIMI-SIDM:Scales}.

To approximate the effects of weak dissipation using our framework, we simply modify the lookback time ratio $\tlookback(\zform)/\tcoll(z=0)$ using our effective collapse time ratio from Sec.~\ref{sec:effective_model}. Specifically, $\tcolldiss = \tcoll \cdot\xi\left(\frac{\sigmamdiss}{\beta\sigmam},\frac{\vloss}{\Vmax}\right)$, thus $\tlookback(\zform)/\tcolldiss(z=0) = \tlookback(\zform)/\xi\,\tcoll(z=0)$. Note that there is an ambiguity regarding the exact elastic cross section value to use for the ratio $\sigmamdiss/\beta\sigmam$ because the cross section is velocity dependent and the subhalo mass (and thus characteristic velocity) changes with time. To be consistent and compare directly with Ref.~\cite{Ando2025SASHIMI-SIDM:Scales}, we evaluate the dissipative collapse time ratio using the final $z=0$ value for $\sigmameff(\Vmax)$. This places a conservative lower bound on the effects of dissipation because the final $z=0$ masses of subhalos are typically lower than the masses at accretion due to stripping, resulting in lower $\Vmax$, greater $\sigmameff(\Vmax)$, and thus lower $\sigmamdiss/\beta\sigmameff(\Vmax)$. We also select dissipative cross sections such that all the subhalos in the mass range of interest are in the weakly dissipative regime, i.e., $\sigmamdiss < \beta\, \sigmameff(\Vmax)$ for all subhalos.\footnote{This follows from the condition $\tscatter/\tcool<1$. The ratio is approximately $\tscatter/\tcool \sim (1/\rho \sigmam v)/(v^2/\Lambda \rho) = \Lambda/\sigmam v^3\sim \sigmamdiss \,g(v/\vloss)/\sigmam < \sigmamdiss/\sigmam$.}

In Fig.~\ref{fig:collapse_fraction_across_models}, we use this semi-analytical framework to calculate the subhalo mass functions and collapse fractions for subhalos around a Milky Way-mass host of mass $10^{12}\msun$. The left panel shows the entire subhalo mass function as well as the mass function for the core collapsed population, while the right panel shows the ratio of the collapsed subhalo mass functions to the total mass functions, labelled $\Fcoll$. All models assume an elastic SIDM cross section with parameters $\sigmamnought=5\cmsquarepergram$ and $w=100 \kms$, identical to Model IV in Ref.~\cite{Ando2025SASHIMI-SIDM:Scales}. Note that this elastic SIDM model is likely excluded by current observations but we use this model purely to illustrate the mass-dependent impact of dissipation on the collapse fraction. We also display the collapse fractions for the dissipative models in Sec.~\ref{sec:dissipative_models}, with parameters $\sigmamdiss=0.045\cmsquarepergram$ and $\vloss=20\kms$. This choice of parameters results in a maximum cross section ratio of $\sigmamdiss/\sigmameff(\Vmax) \lesssim 0.5$, so all subhalos are weakly dissipative.

The purely elastic SIDM model in Fig.~\ref{fig:collapse_fraction_across_models} displays a low core collapse fraction. Over the subhalo mass range $10^7\msun\lesssim \msh \lesssim 10^{11}\msun$, the collapse fraction does not exceed $2\times 10^{-4}$. Thus, for this elastic SIDM model, core-collapsed subhalos with instantaneous masses $\msh \gtrsim 10^7\msun$ orbiting around Milky Way-mass systems are rare. 

Naturally, the impact of introducing the three dissipative models is to increase the core collapse fraction. This must be the case because in our formalism, dissipation can only accelerate core collapse which necessarily leads to a greater fraction of core collapsed subhalos by our criteria. For a subhalo to be characterised as core-collapsed, the lookback time to formation must be at least the core collapse time, i.e., $\tlookback(\zform) \geq \tcoll$. The dissipative timescale results in a reduced collapse timescale of $\tcolldiss \leq \tcoll$ via the formalism in Sec.~\ref{sec:effective_model}, so a greater number of subhalos pass the core-collapsed criteria if dissipation is efficient enough. For the parameters chosen, despite being weakly dissipative, the core collapse fraction is enhanced by up to two orders of magnitude up to $\Fcoll\sim 10^{-2}$ at certain subhalo masses. 

What distinguishes the dissipative models is the mass dependence of the core collapse fraction. The dependence of the core collapse fraction on the subhalo mass mirrors the velocity dependence of the collapse time ratio in Fig.~\ref{fig:collapse_times_heatmap}, which ultimately reflects the cooling curve. The broad shapes of the collapse fraction $\Fcoll(\msh)$ for each model illustrate this. The atomic model displays a narrowly peaked distribution close to $\Vmax \approx \vloss$ while the fixed energy loss model displays a broader $\Fcoll$ enhancement, similar to Fig.~\ref{fig:collapse_times_heatmap}. The dark fermion model displays a gradual rise in $\Fcoll$ followed by an asymptote, also resembling the theoretical collapse time ratio contours in Fig.~\ref{fig:collapse_times_heatmap}.

More subtly, the shape of the collapse fraction in the direction of increasing $\msh$ in the right-most panel of Fig.~\ref{fig:collapse_fraction_across_models} mirrors the contours of constant $\xi=\tcolldiss/\tcoll$ in the direction of decreasing $\vloss/\Vmax$ in Fig.~\ref{fig:collapse_times_heatmap}. The reason is that greater subhalo mass $\msh$ implies greater $\Vmax$ and thus lower $\vloss/\Vmax$ for a fixed $\vloss$. The dark fermion model shows an elevated and approximately constant $\Fcoll$ at high $\msh$ values which corresponds to the flat $\xi$ contours at low $\vloss/\Vmax$ in Fig.~\ref{fig:collapse_times_heatmap}. 
The ordering of the models with respect to the $\msh$ value where $\Fcoll$ reaches its maximum exactly follows the ordering based on the $\vloss/\Vmax$ value where the collapse time ratio contours reach a minimum. Thus, the cooling curve of the individual models is imprinted on the subhalo collapse fraction's mass dependence.

An important consequence of the ability of dissipation to enhance the collapse fraction and vary its mass-dependence is that dissipative SIDM can naturally create a broader range of possible collapse fraction shapes than purely elastic SIDM models parametrised by Eq.~\ref{eq:sidm_cross_section}, i.e., that of a Yukawa interaction. As a result, there will be finite mass ranges for which there exist degeneracies between purely elastic SIDM models and dissipative SIDM models. Said another way, for an observed core collapse fraction $\Fcoll$ over a finite halo mass range, while there may be a set of possible purely elastic SIDM models which explain the observed $\Fcoll$, there could also exist a broader set of dissipative models which also reproduce the same $\Fcoll$. 

In Fig.~\ref{fig:dissipative_sashimi_degeneracy}, we demonstrate this degeneracy using the same semi-analytic formalism as in Fig.~\ref{fig:collapse_fraction_across_models}. In the left-most panel, we plot the collapse fraction mass dependence for two purely elastic models in black and gray, labelled SIDM I and SIDM II, with the same cross section scale $\sigmamnought=70\cmsquarepergram$ but different velocity scales $w$, $120\kms$ and $50\kms$ respectively.\footnote{SIDM I is equivalent to the {GroupSIDM-70} model in \citet{Nadler2025SIDMSimulations}. Our SIDM model labeling differs from \citet{Ando2025SASHIMI-SIDM:Scales}.} SIDM II has a lower $w$ scale, so its elastic cross section begins to decrease at lower velocity scales, and thus lower subhalo mass scales, than SIDM I. Because core collapse times are inversely proportional to the cross section, this results in slower core collapse for SIDM II and thus a lower collapse fraction. Thus, observations of collapse fractions of $\sim 10\%$ at subhalo mass scales of $\sim 10^{10}\msun$ would nominally rule out SIDM II. However, we also plot the collapse fraction corresponding to SIDM II but including a dark fermion model dissipation rate with parameters $\sigmamdiss=0.12\cmsquarepergram$ and $\vloss=5\kms$. This enhances the collapse fraction of the purely elastic SIDM II and approximately agrees with SIDM I at $\msh\approx10^{10}\msun$. Therefore, for a certain range of elastic model parameters, dissipation can mimic the effect of increasing the velocity scale $w$ on the core collapse fraction.

In the right-most panel of Fig.~\ref{fig:dissipative_sashimi_degeneracy}, we demonstrate a similar degeneracy but instead of varying the elastic scattering velocity scale $w$, we vary the elastic cross section normalization $\sigmamnought$. The elastic models plotted in black and gray both use the velocity scale $w=100\kms$ but differ in that the model in black has a greater $\sigmamnought$ value, $25\cmsquarepergram$ compared to $5\cmsquarepergram$. Thus, the model in black has a greater collapse fraction over the subhalo mass range $10^6\msun\lesssim \msh \lesssim 3\times 10^{10}\msun$. We also show the collapse fraction for a dissipative model in teal with the same elastic scattering parameters as the model in gray but with the fixed energy loss dissipative model using parameters $\sigmamdiss=0.07\cmsquarepergram$ and $\vloss=27.5\kms$. Over the subhalo mass range $3\times 10^{9}\msun \lesssim \msh \lesssim 3\times 10^{10}\msun$, the dissipative SIDM produces similar collapse fractions to the larger cross-section elastic model. Thus, over narrow mass ranges, the effect of dissipation can also mimic the effect of increasing the asymptotic elastic cross section $\sigmamnought$. 

We emphasize that degeneracies between elastic and dissipative SIDM models are highly velocity-dependent and thus subhalo mass-dependent and model-dependent. Naively, if we calculate the ratio of the cooling timescale to the elastic scattering timescale, we obtain the following scaling: $\tcool/\tscatter \propto (v^2/\Lambda \rho)/(1/\rho \sigmam v) \propto v^3\sigmam/\Lambda$. At high velocities $v\gg \vloss$, the cooling curve may scale asymptotically like $\Lambda \propto v^\alpha$, e.g., $\alpha=1$ for the fixed energy loss and atomic models, and $\alpha=3$ for the dark fermion model. In the limit of constant cross section $\sigmam$ (or for $w \gg v$), $\tcool/\tscatter \propto v^{3-\alpha}$. So, we expect the fixed energy loss and atomic models to become less effective at accelerating core collapse at greater subhalo masses while the dark fermion model asymptotes to constant effectiveness, which is precisely what we observe in Fig.~\ref{fig:collapse_times_heatmap}. This motivates constraints on the core collapse fraction using halo profiles over a wide mass range, as doing so will distinguish between the underlying elastic versus dissipative SIDM physics.

Overall, we use only two dissipative models and four purely elastic SIDM models as illustrations of this collapse fraction degeneracy over finite subhalo mass ranges. Of course, there is likely a broader space of dissipative models, i.e., cooling curves, which give rise to similar degeneracies. The precise space of possible cooling curve shapes and resulting degeneracies merits further study.


\section{Conclusion}
\label{sec:conclusion}

In this study, we use the cooling curve, a thermally averaged two-body dissipation rate, 
to calculate the acceleration of core collapse times in a model agnostic manner. We calibrate our theory numerically to a fiducial fixed energy loss dissipative model, the same model explored in Refs.~\cite{Essig2018,Batteas2026Core-collapseHalos}, and then confirm our analytics with two qualitatively distinct cooling curves (see Fig.~\ref{fig:cooling_curves}). We then use semi-analytical approximations to probe the implications of different cooling curve shapes on observables such as the collapse fractions of subhalos around Milky Way-mass systems. Overall, we reach the following primary conclusions:
\begin{itemize}
    \item We confirm the findings of previous literature~\cite{Essig2018,Schmidt2026CoolingHalos,Batteas2026Core-collapseHalos} that even weak dissipation can accelerate gravothermal core collapse and decrease the halo collapse times by several orders of magnitude compared to purely elastic SIDM. We verify this across different dissipative microphysical models, modeled in gravothermal fluid simulations using different cooling curves (see Fig.~\ref{fig:qualitative_dissipative_collapse} and \ref{fig:collapse_times_calibration}).
    \item Using only the cooling curve to characterize dissipation, we can analytically calculate the dissipative core collapse timescale using a self-similar, homogeneous core approximation. We numerically calibrate the theory using spherically symmetric gravothermal fluid simulations of a fiducial fixed energy loss model and demonstrate that the framework generalizes by accurately predicting the effects of qualitatively distinct cooling curves on halo core collapse without any recalibration (see Fig.~\ref{fig:collapse_times_calibration} and \ref{fig:collapse_times_heatmap}).
    \item Using semi-analytic methods, we demonstrate the observational implications of dissipation is the increase in the fraction of collapsed halos compared to purely elastic self-interactions. The cooling curve shape, i.e., the velocity-dependence of the dissipation rate, is imprinted on the mass dependence of the halo collapse fraction (see Fig.~\ref{fig:collapse_fraction_across_models}). 
    \item The mass-dependent enhancement in collapse fraction via dissipation leads to a degeneracy in the collapse fraction between varying the elastic cross section and varying the dissipative physics (see Fig.~\ref{fig:dissipative_sashimi_degeneracy}).
\end{itemize}


Our framework builds on previous studies of dissipation-accelerated gravothermal collapse~\cite{Essig2018,Schmidt2026CoolingHalos,Batteas2026Core-collapseHalos} by deriving the broad collapse-time dependence on the cooling curve under a self-similar, homogeneous-core approximation. \citet{Essig2018} developed an empirical fitting function for the core collapse time of fixed energy loss models with low cutoff velocities. \citet{Batteas2026Core-collapseHalos} built on this work by developing a seven-parameter phenomenological collapse-time prescription, validated on the same class of models but including velocity-dependent elastic and inelastic scattering. In our framework, the fundamental input to our model is the cooling curve, with two calibration parameters that describe the effective core luminosity and the dissipation-induced change in the initial core scattering time; the remaining parameters are fixed by purely elastic evolution and are well-established in the existing literature~\cite{Balberg2002GravothermalHoles,Koda2011GravothermalModel}. Although this treatment retains an empirical correction for the initial core scattering timescale, it provides a physically motivated connection between the cooling curve and the core collapse time and generalizes to distinct cooling curves without recalibration. 

Our results imply that astrophysical constraints on the halo core-collapse fraction can effectively probe the underlying cooling curve. At low scattering velocities, this will be possible using upcoming observations of galaxy and cluster-scale strong gravitational lensing, dwarf galaxy stellar kinematics, and stellar stream perturbations, which all constrain the inner densities of low-mass halos (see Ref.~\cite{Drlica-Wagner2019ProbingTelescope,Chakrabarti2022Snowmass2021Matter,Nadler2024ForecastsSurveys,Collaboration2026TheSurvey}). At higher velocities, improved observations of galaxy cluster density profiles, shapes, and mergers will likewise sharpen SIDM constraints~\cite{ODonnell2026AJ0138-2155,Cha2025AAnalyses,Collaboration2026EuclidLight}. As these measurements become more precise, the degeneracies between elastic cross sections and dissipative physics that we have discussed will be probed, potentially allowing astrophysical data to distinguish the effects of elastic versus dissipative SIDM physics.

There are certain limitations and potential future directions that should be noted. First, we do not directly specify the full particle Lagrangians that explain both the dissipative physics and the elastic self-interactions as the goal of this study is to investigate the overall impact of dissipation on halo evolution in a model agnostic manner. However, such a study will be important to inform the space of theoretically reasonable models capable of producing both appreciable elastic self-interactions and dissipation, as well as informing the space of possible qualitatively different cooling curve shapes, of which we only probe three. Second, our numerical simulations and theoretical framework assume spherical symmetry and gravothermal equilibrium. Full cosmological simulations will be necessary to understand the impact of non-equilibrium dynamics on dissipative halo evolution including the effects of mergers, violent relaxation, etc. Third, while we explore the weakly dissipative regime ($\tcool > \tscatter > \tdyn)$, our results may not achieve the same accuracy in the moderately dissipative regime, i.e., $\tcool \lesssim \tscatter$, where assumptions like self-similarity may break down. However, a physical, model-agnostic treatment of the initial coring process and core boundary luminosity based on the cooling curve shape, without empirical fitting, would greatly improve the generalization of this formalism. These directions are beyond the scope of this current work but certainly merit further study. 

Overall, this study forms the theoretical basis for a model agnostic framework of dissipative dark sectors. By calculating the cooling curves of different dissipative dark sectors and mapping the effects to observables such as mass-dependent collapse fractions, we can explore with existing and future data whether there is evidence of dissipative interactions in the dark sector. This is particularly timely considering the plethora of current and upcoming astrophysical data that will probe the properties halos over a wider mass range and with greater statistics than ever before.

\section{Acknowledgements}
The authors would like to acknowledge helpful conversations and feedback from Shahed Shayan Arani, Jared Barron, Floor Broekgaarden, David Curtin, Rouven Essig, Moritz Fischer, George Fuller, Tongyan Lin, Mariangela Lisanti, Megan McDuffie, Julian Muñoz, Maria Ramos, Xuejian Shen, Oren Slone, Phil Van-Lane, and Hai-Bo Yu. 

S.R. is supported by the Eric and Wendy Schmidt AI in Science Fellowship at UC San Diego. E.N.\ acknowledges support from the Lattimer Research Fellowship for Cross-disciplinary Explorations at UC San Diego. All numerical simulations were performed on the Expanse cluster at the San Diego Supercomputer Center (SDSC) at UC San Diego under the SDSC Faculty Fellowship allocation received by E.O.N., and under allocations PHY250038 and CIS251221 from the Advanced Cyberinfrastructure Coordination Ecosystem: Services \& Support (ACCESS) program, which is supported by National Science Foundation grants.   

This work made use of the following software packages: \texttt{Jupyter} \citep{2007CSE.....9c..21P,kluyver2016jupyter}, \texttt{matplotlib} \citep{Hunter:2007}, \texttt{numpy} \citep{numpy}, \texttt{python} \citep{python}, \texttt{scipy} \citep{2020SciPy-NMeth,scipy_8092679}, and \texttt{tqdm} \citep{tqdm_11107065}. Software citation information was aggregated using \texttt{\href{https://www.tomwagg.com/software-citation-station/}{The Software Citation Station}} \citep{software-citation-station-paper,software-citation-station-zenodo}. \texttt{GPT-6.2 Sol} and \texttt{Claude Sonnet 5.5} were used to edit minor details of the figure formatting and to check the final paper draft for typos.

\section{Code and Data Availability}
We make all the simulation data, simulation code, and analysis code publicly available. The simulation data files are hosted on \href{https://zenodo.org/records/24326315}{Zenodo~\aiZenodoSquare}. The fluid simulation code is hosted on \href{https://github.com/sandipmroy/gravothermal_dissipative}{GitHub~\faGithub} and is a modified version of the code developed in Refs.~\cite{Feng2025DarkDots,Zhong2023TheHaloes}. The simulation analysis scripts are also hosted on \href{https://github.com/sandipmroy/dissipative_sidm_analysis_scripts.git}{GitHub~\faGithub} in a separate repository.



\bibliography{apssamp}

\appendix

\section{Reference Quantities with Units}

In Sec.~\ref{sec:reference_quantities}, we define reference quantities derived solely using the NFW scale radius $\rs$ and scale density $\rhos$. In this appendix section, we demonstrate how these quantities vary with $\rs$ and $\rhos$. The fundamental mass and velocity quantities are as follows:
\begin{align}
    \Ms &\approx 13\msun\left(\frac{\rs}{\kpc}\right)^3\left(\frac{\rhos}{\msun/\kpc^{3}}\right),\\
    \vs &\approx 7.4{\metre}{\second^{-1}}\,\left(\frac{\rs}{\kpc}\right)\left(\frac{\rhos}{\msun/\kpc^{3}}\right)^{1/2}\,.
\end{align}
$\Ms$ is the scale mass and $\vs$ is the scale radius. The microphysical reference quantities are as follows:
\begin{align}
    \sigmams &\approx 4.8\times 10^{9}{\cm^2}{\gram^{-1}} \left(\frac{\rs}{\kpc}\right)^{-1}\left(\frac{\rhos}{\msun/\kpc^{3}}\right)^{-1},\\
    \kappams &\approx 1.5\times 10^{-7}\gram\cm^{-1}\second^{-1}\left(\frac{\rs}{\kpc}\right)^2\left(\frac{\rhos}{\msun\kpc^{-3}}\right)^{3/2},\\
    \Ls &\approx 3.2\times 10^{21} \erg\second^{-1}\left(\frac{\rs}{\kpc}\right)^5\left(\frac{\rhos}{\msun\kpc^{-3}}\right)^{5/2}  \,,\\
    \Lambdas &\approx 6\times 10^{-30}\frac{\erg\second^{-1}\cm^3}{(\GeV/c^2)^2}\left(\frac{\rs}{\kpc}\right)^2\left(\frac{\rhos}{\msun\kpc^{-3}}\right)^{5/2}.
\end{align}
$\sigmams$ is the reference scale cross section over mass, $\kappams$ is the thermal conductivity multiplied by the particle mass, $\Ls$ is the luminosity, and $\Lambdas$ is the dissipation rate. 

\subsection{NFW Halo Properties\label{sec:nfw_properties}}

In this subsection, we define important NFW halo relations~\cite{Navarro1997AClustering} which are used throughout this text. To recap, recall that the NFW density profile is the following:
\begin{align}
    \rhonfw(r) &= \frac{\rhos}{\left(\frac{r}{\rs}\right)\left(1 + \frac{r}{\rs}\right)^2}\,.
\end{align}

For this density profile shape, the enclosed mass of the halo is as follows:
\newcommand{\Mnfw}{M_{\rm nfw}}
\newcommand{\fnfw}{f_{\rm nfw}}
\newcommand{\rmax}{R_{\rm max}}
\begin{align}
    \Mnfw(<r) &= 4\pi\rhos \rs^3\,\fnfw(x)\,,\\
    \fnfw(x) &= \log\left(1 + x\right) - \frac{x}{(1+x)}\,,
\end{align}
where $x = r/\rs$. The maximum circular velocity of the halo, $\Vmax$, is the circular velocity at the radius scale $\rmax$ of the maximum value of $\sqrt{G\Mnfw(<r)/r}$ and is as follows:
\newcommand{\xmax}{x_{\rm max}}
\begin{align}
    \rmax &\approx 2.16258 \,\rs\,,\\
    \Vmax &\approx \left(4\pi G \rhos\rs^2\, \frac{\fnfw(\xmax)}{\xmax}\right)^{{1}/{2}} \approx 0.465\,\vs\,,
\end{align}
where $\vs = \rs/\tdyn = \rs\sqrt{4\pi G \rhos}$ and $\xmax = \rmax/\rs$. 

\newcommand{\Mvir}{M_{\rm vir}}
\newcommand{\Rvir}{R_{\rm vir}}
\newcommand{\rhocrit}{\rho_{\rm crit}}
We can relate the scale radius and density to the overall halo properties: the concentration $c$ and the total halo mass $\Mvir$. Specifically, the concentration is defined as
\begin{align}
    c &= \Rvir/\rs\,.
\end{align}
Using the relation that $3\Mvir/4\pi \Rvir^3 = \Delta\rhocrit$, where $\Delta$ is the critical virial overdensity assumed to be $\sim 200$ and $\rhocrit$ is the critical density of the universe (for a more detailed treatment, see Ref.~\cite{Bryan1998}), the scale density is as follows:
\begin{align}
    \rhos &= \frac{1}{3}\frac{\Delta \rhocrit\,c^3}{\fnfw(c)} = \frac{\Mvir}{4\pi \rs^3\,\fnfw(c)}\,.
\end{align}

These relations are sufficient to describe the relations between cosmological parameters and the NFW scale parameters for the purposes of this study.

\section{Cooling Curve Derivations\label{sec:cooling_curve_derivation_app}}

\subsection{Procedure for Calculating the Cooling Curve}

\newcommand{\vecvela}{\vec v_a}
\newcommand{\vecvelb}{\vec v_b}
\newcommand{\vecvrel}{\vec v_{\rm rel}}
\newcommand{\vela}{v_a}
\newcommand{\velb}{v_b}
\newcommand{\ma}{m_a}
\newcommand{\mb}{m_b}
\newcommand{\vecVcom}{\vec V_{\rm COM}}
\newcommand{\Vcom}{V_{\rm COM}}
\newcommand{\vrms}{v_{\rm rms}}
We define the cooling curve as a general thermal average over all two-body dissipative processes in Eq.~\ref{eq:general_cooling_curve_equation}. We assume that the dark matter particles involved in the process are thermally distributed according to a Maxwell-Boltzmann distribution. To understand the calculation, consider the case of a single dissipative two-body process between two species $a$ and $b$ with velocities $\vecvela$, $\vecvelb$, relative velocity $\vecvrel=\vecvela-\vecvelb$, dissipative cross section $\sigmadiss(\vrel)$, and energy loss $\Eloss(\vrel)$. Kinematically, we can decompose the incoming kinetic energy of the two particles into a centre-of-mass (COM) term and a relative term:
\begin{align}
    \frac{1}{2}\ma \vela^2 + \frac{1}{2}\mb \velb^2 &\equiv \frac{1}{2}(\ma+\mb)V_{\rm com}^2 + \frac{1}{2}\mu \vrel^2\,,
\end{align}
where we have defined the following terms:
\begin{align}
    \vecVcom &= \frac{\ma \vecvela + \mb \vecvelb}{\ma+\mb},\\
    \mu &= \frac{\ma\mb}{\ma+\mb}\,.
\end{align}

Assuming these two species are thermalized and share the same temperature, each individual species should follow a Maxwell-Boltzmann distribution, resulting the following joint distribution scaling:
\begin{align}
    \fMaxwellBoltzmann(\vela,\velb) &\propto e^{-\frac{\ma \vela^2}{2  T}}\cdot e^{-\frac{\ma \vela^2}{2  T}}\notag\\
    &\propto e^{-\frac{1}{2 T}\left(\ma\vela^2+\mb\velb^2\right)}\notag\\
    &\propto e^{-\frac{(\ma+\mb)\Vcom^2}{2 T}}\cdot e^{-\frac{\mu \vrel^2}{2 T}}
\end{align}

For the cooling curve, the only terms that alters the integral is the relative velocity $\vrel$ so we will only be sensitive to the relative term in the joint distribution. Equivalently, we can boost into the center of mass frame of the gas species where $\vecVcom=0$ and thus end up with the following joint Maxwell-Boltzmann distribution:
\begin{align}
    \fMaxwellBoltzmann(\vrel) = \left(\frac{\mu}{2\pi T}\right)^{3/2}e^{-\mu \vrel^2/2T}
\end{align}

Instead of describing the distribution function in terms of temperature $T$, we will instead use the single-particle one-dimensional velocity dispersion $v$, which is the same dispersion used in our gravothermal fluid framework (see Sec.~\ref{sec:numerical_sim_method}):
\begin{align}
    v &= \left(\frac{1}{6}\int_0^\infty 4\pi w^2dw\,\,\fMaxwellBoltzmann(w)\,w^2\right)^{\frac{1}{2}} = \left(\frac{T}{2\mu}\right)^{\frac{1}{2}}\,,\label{eq:one_dim_velocity_dispersion}
\end{align}
where the factor of six comes from dividing by the number of dimensions (three) and the number incoming velocity dispersions (two, for two-body scatterings).

The thermally-averaged dissipation rate for this specific two-body process is given by the following integral:
\begin{align}
    \Lambda(v) &= \frac{n_a n_b}{\rho^2}\expval{\Eloss(\vrel) \sigmadiss(\vrel)\vrel}\,,\notag\\
    &= \frac{n_a n_b}{\rho^2}\int_0^\infty 4\pi w^2 dw\,\fMaxwellBoltzmann(w)\,\Eloss(w) \sigmadiss(w)\,w\,,\notag\\
    &= \frac{n_a n_b}{\rho^2}\left(\frac{1}{4\pi v^2}\right)^{3/2}\notag\\
    &\,\quad\times\int 4\pi w^2 dw \,e^{-w^2/4v^2}\Eloss(w)\sigmadiss(w)\,w\label{eq:general_cooling_curve_integral}
\end{align}

\subsection{Generalizing the Cooling Curve Form}

We can further simplify Eq.~\ref{eq:general_cooling_curve_integral} by writing the integral in terms of dimensionless variables, so the cooling curve is described in terms of a dimensionful prefactor and a dimensionless integral. First, let us split up $\Eloss(w)$ and $\sigmadiss(w)$ into a dimensionful constant and dimensionless function of velocity as follows:
\begin{align}
    \Eloss(w) &= \Econst \cdot\epsilon\left(\frac{w}{\vconst}\right)\,,\\
    \sigmadiss(w) &= \sigconst \cdot s\left(\frac{w}{\vconst}\right)\,,
\end{align}
where $\epsilon$ and $s$ are dimensionless functions of the velocity ratio $w/\vconst$. We relate $\vconst$ to $\Econst$ as follows:
\begin{align}
    \Econst &= {2\mu} \vconst^2\,,
\end{align}
where $\mu$ is the reduced mass. Note that this is a useful definition because it relates $\Eloss$ to a velocity scale in the dissipative process. A reasonable choice of $\vconst$ could result in $\epsilon\lesssim 1$ for all characteristic $w$ values in the system.\footnote{As an example, consider the ionization of neural Hydrogen via collisions with free electrons (in the Standard Model). In that case, a natural choice is $\Econst = 13.6\eV$ because each ionizing collision will release the Hydrogen binding energy.}

With these functional forms, we can also define the dimensionless variables $x = v/\vconst$ and $y = w/2v$. Plugging into Eq.~\ref{eq:general_cooling_curve_integral} results in the following dissipation rate:
\begin{align}
    \Lambda(v) &= \frac{8}{\sqrt{\pi}}\frac{n_a n_b}{\rho^2} \,2\mu \vconst^2\,\sigconst v\notag\\
    &\quad \times\int_0^\infty dy\,y^3\,e^{-y^2} \epsilon\left(2y\frac{v}{\vconst}\right)\, s\left(2y\frac{v}{\vconst}\right)\,.
\end{align}
 
We can simplify further by defining the species fractions:
\begin{align}
    x_i = \frac{m_i n_i}{\rho}\,,
\end{align}
where $i \in \{a,b\}$. Using these definitions, we reach the following functional form:
\begin{align}
    \Lambda(v) &= \frac{4}{\sqrt{\pi}} \frac{2\sigconst}{(m_a+m_b)}\, v^3 \,g\left(\frac{v}{\vconst}\right)\,,\label{eq:cooling_curve_first_principles}
\end{align}
where we have defined
\begin{align}
    g\left(\frac{v}{\vconst}\right) &= 2\, x_a x_b\,\left(\frac{\vconst}{v}\right)^{2}\notag\\
    &\quad \times\int_0^\infty dy\, y^3\,e^{-y^2} \epsilon\left(2y\frac{v}{\vconst}\right)\, s\left(2y\frac{v}{\vconst}\right)\,.\label{eq:gfunc_first_principles}
\end{align}

Note that this is the same form defined in Eq.~\ref{eq:parametrised_cooling_curve_eq}, but with the following definitions:
\begin{align}
    \sigmamdiss &= \frac{2\sigconst}{(m_a+m_b)}\,,\\
    \vconst &= \vloss\,.
\end{align}

Thus, this form is generic to all two-body dissipative processes. The choice of parameters $\vconst$ and $\sigconst$ fundamentally determine how to interpret the quantities $\sigmamdiss$ and $\vloss$. 

If there is a single particle involved in the two-body collisions, then this formula needs to be modified by multiplying by a factor of $1/2$. The reason is that there are fewer unique two-body particle interactions for a single-species number density $n$. 
As pointed out by Ref.~\cite{Batteas2026Core-collapseHalos}, this correction is relevant for the fixed energy loss model defined in Sec.~\ref{sec:dissipative_models} and detailed in the proceeding subsection~\ref{sec:fel_cooling_curve_derivation}. For the purposes of this study, we are purely interested in the broad dependence of gravothermal evolution on the cooling curve shape, regardless of the model, so we absorb the factor of two implicitly in our reported $\sigmamdiss$. 


\subsection{Fixed-Energy Loss Model\label{sec:fel_cooling_curve_derivation}}

We adopt the fixed energy loss model from Ref.~\cite{Essig2018} as our fiducial dissipative model so we can compare our results directly. The model consists of a single-particle dark sector of mass $\mchi$ with an elastic interaction cross section $\sigma$ and constant dissipative cross section $\sigmadiss$. In this model, each dissipative dark sector particle interaction releases a fixed amount of energy, $\Eloss$. The fixed energy loss introduces the following kinematic constraint for the incoming particles in the center of mass frame ($\vecVcom=0$): 
\begin{align}
    \frac{1}{2}\mu \vrel^2  &\geq \Eloss,\\
    \therefore \vrel &\geq 2\vloss
\end{align}
where we define
\begin{align}
    \mu &= \mchi/2\,,\\
    \vloss &= \sqrt{\Eloss/\mchi}\,.
\end{align}

The thermally-averaged dissipation rate is as follows:
\begin{align*}
    \Lambda(v) &= \frac{n^2}{\rho^2}\expval{\Eloss(\vrel) \,\sigmadiss\,\vrel}\\
    &= \frac{\sigmadiss \Eloss}{\mchi^2\left(4\pi v^2\right)^{3/2}} \int_{2\vloss}^\infty 4\pi w^2 dw\, e^{- w^2/4 v^2}\, \cdot w
\end{align*}
The integral simplifies to the following form:
\begin{align}
    \Lambda(v) &= \frac{4}{\sqrt{\pi}}\, \frac{\sigmadiss}{\mchi} v^3\,\left(\frac{\vloss}{v}\right)^2\left(1 + \frac{\vloss^2}{v^2}\right)\,e^{-\frac{\vloss^2}{v^2}}\\
    &\equiv \frac{4}{\sqrt{\pi}} \frac{\sigmadiss}{\mchi} v^3 \,\gheuristic\left(\frac{v}{\vloss}\right)
\end{align}
where we've defined
\begin{align}
    \gheuristic(x) &= x^{-2}\,\left(1 + x^{-2}\right)\,e^{- 1/x^{2}}\,.
\end{align}

Comparing to the general form in Eqs.~\ref{eq:cooling_curve_first_principles} and \ref{eq:gfunc_first_principles}, we can derive more intuition about the different variables. In the fixed energy loss model, the natural choices of the dimensionful quantities are $\Econst=\Eloss$, $\vconst=\vloss$, and $\sigconst=\sigmadiss$. 

\subsection{\label{sec:atomic_cooling_derivation}Atomic Model}

In order to explore the form of a more sophisticated and complex cooling function, we consider a minimal atomic dark sector without dark molecular cooling or dark metal cooling. In this model, the total dissipation rate is a sum over four different collisional dissipation rates: collisional excitation, collisional ionization, electron-proton recombination, electron-proton bremsstrahlung.\footnote{We ignore possible inverse Compton scattering with dark CMB photons. For Standard Model (SM)-like masses and couplings, this rate is typically negligible compared to atomic processes at galactic densities and temperatures. In our case, we simply want to explore a more complex cooling curve shape so the atomic rates are sufficiently different from the other dissipative rates we probe, providing a good test of our modeling.}

Often, in the contexts of cosmological simulations, determining the fraction of the dark Hydrogenic number density that is ionized and neutral requires using the assumption of collisional ionisation-recombination equilibrium, which broadly holds in the regime where the local dynamical timescales are longer than the ionization and recombination timescales. This will not be true in general for our scenario since we aim to study the regime where dissipation is weak and the dark matter is weakly self-interacting. Nonetheless, we still use this assumption because we are mainly interested in modeling the gravothermal evolution of halos with cooling curves of arbitrary shapes. In particular, we are not interested in specifically testing the microphysical atomic dark matter model; rather, we aim to understand the phenomenological implications of its cooling curve shape.

To make things simple, we will use the typical Standard Model two-body rates used in all simulation suites and rescale the rates based on the ratios of the fundamental particle parameters. Below is the broad representation of the main equations for the Standard Model as a function of temperature $T$:
\begin{align}
    \Lambdabrem(T) &= \Pbrem\left(T\right)\,\xion^2\label{eq:lambdabremgeneral}\\
    \Lambdacollexc(T) &= \Pcollexc\left(T\right)\,\xion(1-\xion)\label{eq:lambdacollexcgeneral}\\
    \Lambdacollion(T) &= \Pcollion\left(T\right)\,\xion(1-\xion)\label{eq:lambdacolliongeneral}\\
    \Lambdarecomb(T) &= \Precomb\left(T\right)\,\xion^2\label{eq:lambdarecombgeneral}
\end{align}
where we define the number density fractions $\xion$ (which follow from assuming collisional ionization-recombination equilibrium):
\begin{align}
    \xion(T) &= \frac{\Rcollion(T)}{\Rcollion(T) + \Rrecomb(T)}\,.
\end{align}
\newcommand{\alphaadm}{\alpha_{\rm atomic}}
The exact numerical forms of these equations are listed in Ref.~\cite{Rosenberg2017CoolingSector,Barron2026PushingConstraints} and the appendices of Ref.~\cite{Hopkins2017FIRE-2Formation} and are derived by Refs.~\cite{Black1981TheClouds,Spitzer1978PhysicalMedium,Osterbrock1989AstrophysicsNuclei,Cen1992AMethodology,Katz1995CosmologicalTreeSPH,Verner1996AtomicTemperature,Rybicki1986RadiativeAstrophysics,Rosenberg2017CoolingSector} for the Standard Model. We simply rescale the temperature dependencies using the factor $\rEbind$ as well as rescale the overall normalization for all rates using the factor $\alphaadm$. Crucially, this choice does not alter the relative strengths of the different dissipative rates (hence, the cooling curve shape is preserved), but it does normalize the overall cooling curves used in our study. The rescaled rates are as follows, where we have described the functions in terms of a dimensionless velocity dispersion-based variable $x$ which we will define shortly:\footnote{Once again, note that the form of these equations follows directly from Refs.~\cite{Black1981TheClouds,Spitzer1978PhysicalMedium,Osterbrock1989AstrophysicsNuclei,Cen1992AMethodology,Katz1995CosmologicalTreeSPH,Verner1996AtomicTemperature,Rybicki1986RadiativeAstrophysics,Hopkins2017FIRE-2Formation,Rosenberg2017CoolingSector}.}
\newcommand{\taufive}{\tau_{5}}
\newcommand{\alphacollexc}{\alpha_{\rm coll-exc}}
\newcommand{\alphacollion}{\alpha_{\rm coll-ion}}
\newcommand{\alpharecomb}{\alpha_{\rm recomb}}
\begin{align}
    \Pbrem(x) &= x\\
    \Pcollexc(x) &= \alphacollexc \cdot\taufive(x) \notag\\
    &\quad \times\,\exp\left[-\frac{118348}{x^2}\right]\\
    \Pcollion(x) &= \alphacollion\cdot x\,\taufive(x)\notag\\
    &\quad \times \exp\left[\frac{-157809.1}{x^2}\right]\\
    \Precomb(x) &= \alpharecomb \cdot \left(\frac{1.774}{x}\right)\notag\\
    &\, \times\left(1 + \frac{x}{1.774}\right)^{-0.252}\left(1 + \frac{x}{838.81}\right)^{-1.748},
\end{align}
where we have introduced the following functions and constants:
\begin{align}
    \taufive(x) &= \left[1 + \left(\frac{x^2}{10^5}\right)^{1/2}\right]^{-1},\\
    \alphacollexc &= 2.03\times 10^8\,,\\
    \alphacollion &= 3.45\times 10^5\,,\\
    \alpharecomb &= 2.8\times10^{10}\,.
\end{align}

The recombination and collisional excitation rates are as follows:
\begin{align}
    \Rcollion(x) &= x\,\taufive(x)\,\exp\left[-\frac{157809.1}{x^2}\right]\,,\\
    \Rrecomb(x) &= 1.36\times\left(\frac{1.774}{x}\right)\left(1 + \frac{x}{1.774}\right)^{-0.252}\notag\\
    &\quad\times\left(1 + \frac{x}{838.81}\right)^{-1.748}\,.
\end{align}

All the predominant numerical factors are determined by fitting functions applied to the SM cooling rates. Thus, these functional forms and numerical factors preserve the overall shape of the atomic cooling curve because the relative strengths of each process is preserved.

In order to vary the overall normalization and velocity dependence of the atomic cooling curve, we simply specify the parameters $\alphaadm$ and $\rEbind$. Specifically, $\alphaadm$ sets the overall normalization of all rates in the cooling curve while $\rEbind$ multiplies the velocity dispersion term. 

The velocity dependence of the cooling rate is determined by the input variable $x$, which we define as the dimensionless variable $x=v/\vloss$. Thus, we can write the effective atomic cooling curve as follows:
\begin{align}
    \Lambda(v) &= \frac{4}{\sqrt{\pi}}\,\sigmamdiss\, v^3\cdot \alphaadm\notag\\
    &\quad\times\sum_i\left(\frac{v}{\vloss}\right)^{-3} X_{a_i}\,X_{b_i}\,P_i\left(\frac{1}{\sqrt{\rEbind}}\frac{v}{\vloss}\right)\,,
\end{align}
where $i$ denotes the dissipative process, $X_{a_i}$ and $X_{b_i}$ are the number density fractions for rate $i$ (see Eqs.~\ref{eq:lambdabremgeneral}--\ref{eq:lambdarecombgeneral}). This rate is equivalent to Eq.~\ref{eq:atomic_cooling_rate} where we absorb the velocity dependence of the atomic cooling processes into the following function:
\begin{align}
    \gatomic(x) &= \sum_i g_i(x)\,,\\
    g_i(x) &= \frac{\alphaadm}{x^3}\,X_{a_i} X_{b_i}\,P_i\left(\frac{x}{\sqrt{\rEbind}}\right)\,.
\end{align}

In our analyses, we use the following scaling and velocity normalization values to reformulate the atomic cooling rate:
\begin{align}
    \alphaadm &= 6.5\times 10^{-5}\,,\\
    \rEbind &= 10^{-4}\,.
\end{align}

These parameter choices are not arbitrary. Their values make sense when we consider the dimensionful scales and units in the original atomic questions. 

In this study, we require that $\gatomic(x) \sim \order{1}$ and that it becomes appreciable at velocity dispersion values $v\approx \vloss$, i.e., $x\approx 1$. For the SM, atomic cooling rates become appreciable at temperatures $T \approx 10^4\K$. Thus, the ``right" dimensionless scale is simply $\tilde T = T/10^4\K$. At $\tilde T = 1$, the atomic cooling curve will become appreciable. This is essentially what the parameter $\rEbind = 10^{-4}$ represents: $T = \tilde T \cdot 10^4\K \sim (v/\vloss)^2/(10^{-4})$. The atomic cooling curve will rise sharply at $v/\vloss \approx 1$, as desired. 

The choice of $\alphaadm = 6.5\times 10^{-5}$ derives from the units used to express the typical SM rates. The prefactors in most of the listed rates (e.g., $\alphacollexc$, $\alpharecomb$, etc.) implicitly have units of $\erg\cm^3\second^{-1}$. The peak of the SM atomic cooling curve occurs at approximately $T \approx 10^{4.5}\K$ where $\Lambda \approx 2\times 10^{-22}\erg\cm^3\second^{-1}$. To ensure $\gatomic(x) \lesssim 1$ at this temperature, that requires that $\alphaadm\cdot 2\times 10^{-22}\erg \cm^3\second^{-1}/[3.7\times 10^{-27}\erg \cm^3\second^{-1}\times (10^{4.5}\K/10^4\K)^{3/2}] \lesssim 1$.\footnote{The rate of $3.7\times 10^{-27}\erg \cm^{3}\second^{-1}$ derives from the bremsstrahlung rate prefactor in \citet{Rosenberg2017CoolingSector}. We normalize all atomic rates with this prefactor.} Thus, $\alphaadm \lesssim 10^{-4}$. Our choice of $\alphaadm = 6.5\times 10^{-5}$ ensures that the $\gatomic(x)\lesssim 1$ over the range of velocities that we probe in this study.

\section{Dimensionless Fluid Equations for Numerical Solving\label{sec:dimensionless_fluid_eqs_for_numerics}}

To solve the fluid equations numerically, we convert Eqs.~\ref{eq:mass_from_density}-\ref{eq:sidm_entropy_equation} into their dimensionless form, which can then be solved numerically.\footnote{For a detailed derivation of the fundamental gravothermal fluid equations, see Refs.~\cite{Kremer2010AnGases,Ahn2005FormationHalos,Balberg2002Self-InteractingCatastrophe,Outmezguine2023}.} We define the dimensionless ratios for each physical quantity $x$ as their ratio with the dimensionful NFW reference quantities in Sec.~\ref{sec:reference_quantities}, and denote them $\hat x = x / x_s$. We then derive the following dimensionless fluid equations:
\begin{align}
    \pdv{\Mhat}{\rhat} &= \rhat^2 \rhohat\,,\\
    \pdv{(\rhohat \vhat^2)}{\rhat} &= - \frac{\Mhat\rhohat}{\rhat^2}\,,\\
    \frac{\Lhat}{\rhat^2} &= -\kappamhat \pdv{\vhat^2}{\rhat}\,,\\
    \rhohat \vhat^2 \left(\pdv{}{\that}\right)_{\Mhat} \log\left(\frac{\vhat^3}{\rhohat}\right) &= - \frac{1}{\rhat^2}\pdv{\Lhat}{\rhat} - \Lambdahat \rhohat^2\,,
\end{align}
where we have defined $\kappamhat = \kappa \mchi / \kappams = (3 a\beta/2) \rhohat \vhat^3 \sigmamhat$.

We begin our numerical simulations with a dimensionless NFW distribution as the initial condition and split up the halo into 150 spherical shells where the $i$th shell has an inner and outer radius $\rhatinneri$ and $\rhatouteri$, as well as the properties $\Mhat_i$, $\rhohat_i$, $\uhat_i$ where $\uhat_i = \frac{3}{2}\vhat_i^2$. $\Mhat$ is a fixed, stationary value for each shell $i$. We then evolve the inner and outer radii, the internal velocity dispersion, and the resulting density for each shell via the dimensionless fluid equations, keeping the individual shell masses $\Mhat_i$ constant. We do this with small time steps $\Delta \that$ such that $\Delta \uhat/\uhat < 10^{-3}$ and we linearise the dimensionless fluid equations. The boundary conditions enforced are zero inner luminosity, $\Lhat_0=0$. Our simulation code we use is publicly available on \href{https://github.com/sandipmroy/gravothermal_dissipative}{\texttt{GitHub}~\faGithub} and is a modified version of the code developed in Refs.~\cite{Zhong2023TheHaloes,Feng2025DarkDots}, also available on \href{https://github.com/ymzhong/gravothermal}{\texttt{GitHub}}.

We note that this numerical approach uses the same methodology established in Refs.~\cite{Pollack2015SUPERMASSIVEMATTER,Balberg2002Self-InteractingCatastrophe,Feng2021SeedingBaryons,Feng2025DarkDots,Zhong2023TheHaloes,Essig2018,Outmezguine2023,Nishikawa2020AcceleratedHalos} and further developed for dissipative SIDM in Refs.~\cite{Essig2018,Schmidt2026CoolingHalos,Batteas2026Core-collapseHalos}. There are several publicly available codes which evolve the same set of spherical gravothermal equations with the same methodology, as well as new codes which use spherically-symmetric N-body-like approaches~\cite{Kamionkowski2026NumericalMatter,Kamionkowski2026EvolutionPhysics,Blaff2021SPHerical:Models}.

\section{\label{sec:sidm_core_collapse_derivation}A Brief Derivation of Gravothermal Core Collapse with Dissipation}

One of the striking phenomenological implications of appreciable dark sector self-interactions is the process of gravothermal core formation and eventual core collapse, which has significant implications for the inner densities of galaxies on a range of mass scales. Dissipation can further accelerate the process of core collapse. In this section, we review the essential physics of gravothermal core collapse. For a more detailed review of the elastic case, see Refs.~\cite{Lynden-Bell1980OnCatastrophe,Balberg2002Self-InteractingCatastrophe,Koda2011GravothermalModel,Outmezguine2023}.

\subsection{Self-Similar Physics\label{sec:self_similar_scaling}}
An important consequence of the fluid equations in the LMFP regime is that they admit a self-similar solution which holds until the eventual gravothermal collapse phase. This treatment does remarkably well at describing the evolution of the central densities and velocity dispersions observed in both spherically symmetric fluid simulations as well as cosmological N-body simulations. Thus, it forms the basis of our modeling. Fundamentally, the physical properties of the halo can be expressed as a product of a dimensonful, time-dependent core component and a dimensionless, time-independent component: 
\begin{align}
    r &= \rc(t) \,\rstar\\
    M &= \Mc(t)\,\Mstar(\rstar)\\
    \rho &= \rhoc(t)\,\rhostar(\rstar)\\
    v(t) &= \vc(t)\,\vstar(\rstar)\\
    L(t) &= \Lc(t)\,\Lstar(\rstar)\\
    \Lambda(t) &= \Lambdac(t)\,\Lambdastar(\rstar)
\end{align}
The core quantities are dimensionful but the starred quantities are dimensionless. We can define our ``core" quantities in terms of the core density $\rhoc$ and core radius $\rc$ as follows:
\begin{align}
    \Mc &= 4\pi \rc^3 \rhoc\,,\label{eq:Mcore}\\
    \vc &= \left(\frac{G\Mc}{\rc}\right)^{1/2}\,,\label{eq:vcore}\\
    \Lc &= \frac{3}{2}\beta\frac{\Mc\vc^2}{\trelaxcore}\,,\label{eq:Lcore}\\
    \Lambdac\,\rhoc^2 &= \frac{\Lc}{4\pi \rc^3} = \frac{3}{2}\beta\frac{\rhoc\vc^2}{\trelaxcore},\label{eq:Lambdacore}\\
    \Lambdastar &= \frac{8}{3a\sqrt{\pi}}\left(\frac{\sigmamdiss}{\beta\sigmam}\right)\vstar^3\,g\left(\frac{v}{\vloss}\right),\label{eq:Lambdastar}
\end{align}
where we define the core relaxation time as follows:
\begin{align}
    \trelaxcore &= \frac{1}{a\rhoc\sigmam\vc}
\end{align}

We also assume that the cooling function follows the general form in Eq.~\ref{eq:parametrised_cooling_curve_eq}. To review, $\sigmamdiss$ is the dissipation cross section over mass, $\vloss$ is the exponential cutoff scale in the dissipation rate and $g(x)$ is a dimensionless function governed by the particle microphysics.   

We can impose boundary conditions on the core quantities. Assuming that the outer halo profile (where $r>\rc$) is relatively unchanged by the process of gravothermal collapse, the outer densities should follow a time-independent power-law function of radius. Specifically, we assume that the density has the following functional form at a given radial distance $\rstar$: $\rho(\rstar\gg \rc) \approx \rhoc (\rstar/\rc)^{-\gamma}$. Imposing time-independence gives the following scaling relation: $\rhoc \propto \rc^{-\gamma}$. Because all quantities are self-similar, this ensures that the outer halo quantities are also power laws of $\rstar$ but with different exponents. The functional forms of the core quantities in \cref{eq:Mcore,eq:vcore,eq:Lcore} result in the following scaling relations:\footnote{Note that in the case of purely gravitational self interactions, e.g., stellar scattering in globular clusters, the scaling of the luminosity would differ because the viscosity has a different functional dependence on the density, velocity, etc.}
\begin{align}
    \rhoc &\propto \rc^{-\gamma}\label{eq:rhocscaling}\\
    \Mc &\propto \rc^{3-\gamma}\label{eq:Mcscaling}\\
    \vc^2 &\propto \rc^{2-\gamma}\label{eq:vcscaling}\\
    \Lc &\propto \rc^{6 - \frac{7}{2}\gamma}\label{eq:Lcscaling}
\end{align}


In order to determine the value of $\gamma$, we use the inner physical core quantities $\rhoc$ and $\vc$, which can be readily measured in the fluid simulations. We check their scaling relations during the core evolution phase. We find $\gamma \approx 2.2$, in agreement with previous numerical simulations, such as Refs.~\cite{Balberg2002Self-InteractingCatastrophe,Koda2011GravothermalModel} which find values of $\gamma= 2.19$ and $\gamma=2.22$. We provide further details in App.~\ref{sec:gamma_p_calibration}. For the remainder of this section, we will treat $\gamma$ as a dimensionless variable.

\subsection{\label{sec:starred_eqs}Starred Fluid Equations}

With the defined quantities in Eqs.~\ref{eq:Mcore}--\ref{eq:Lambdacore}, we can rewrite the spherically symmetric gravothermal fluid equations in terms of the dimensionless starred quantities~\cite{Balberg2002Self-InteractingCatastrophe}:
\begin{align}
    \pdv{\Mstar}{\rstar} &= \rstar^2\rhostar, \\
    \pdv{(\rhostar \vstar^2)}{\rstar} &= - \frac{ \Mstar \rhostar}{\rstar^2},\\
    \frac{\Lstar}{\rstar^2} &= - \rhostar\vstar^3 \pdv{\vstar^2}{\rstar},\\
    \rhostar \vstar^2 \left[c_1 - c_2\dv{\log(\vstar^3/\rhostar)}{\log \Mstar}\right] &=  \frac{1}{\rstar^2}\pdv{\Lstar}{\rstar} + \Lambdastar, 
\end{align}
where the constants $c_1$ and $c_2$ are defined as follows:
\begin{align}
    c_1 &= -\frac{\Mc\vc^2}{\Lc}\partial_t\log(\vc^3/\rhoc)\label{eq:c1_eigenval}\\
    c_2 &= -\frac{\Mc\vc^2}{\Lc}\partial_t \log\Mc \label{eq:c2_eigenval}
\end{align}

These starred equations can be solved numerically to find the time-independent profile which then gets scaled by a time-dependent core density and core radius. They require the following basic boundary conditions:
\begin{align}
    \rhostar(0) = 1,\, \vstar(0) = 1,\, \Mstar(0) = 0,\, \Lstar(0) = 0,
\end{align}
where we are effectively just normalising $\rhostar$ and $\vstar$ s.t. $\rho(r=0) = \rhoc$ and $v(r=0) = \vc$, and specifying that the inner enclosed mass and the inner luminosities are zero.

These equations mirror the dimensionless gravothermal fluid equations used for numerical solving in App.~\ref{sec:dimensionless_fluid_eqs_for_numerics}. The key difference is that in App.~\ref{sec:dimensionless_fluid_eqs_for_numerics} the dimensionful quantities are related to the initial NFW scale values and do not evolve with time.

\begin{figure*}[t!]
\centering
\includegraphics[width=0.495\textwidth]{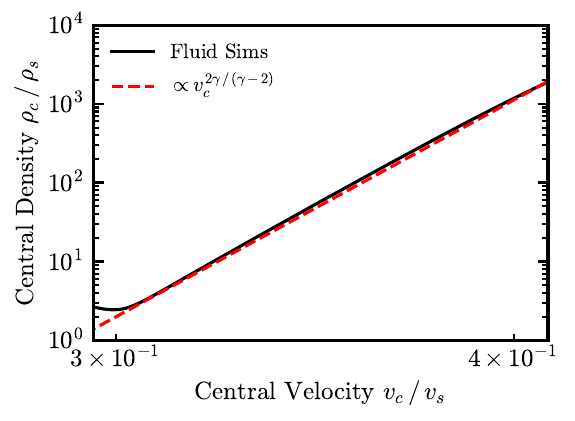}
\includegraphics[width=0.495\textwidth]{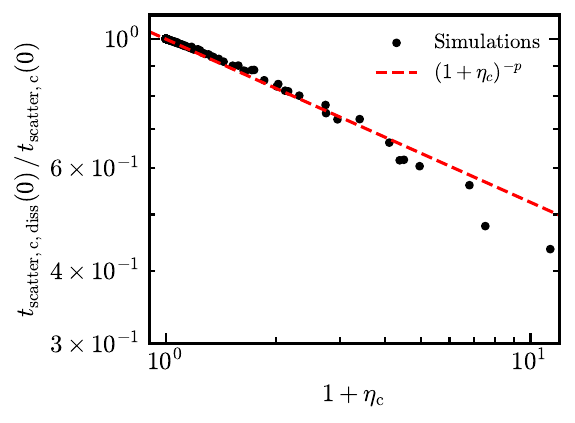}
\vspace{-1em}
\caption{\justifying
\label{fig:gamma_p_calibration} 
\emph{Left panel}: Core densities and velocities for a purely elastic fluid simulation ($\sigmam = 0.1\sigmams$) during the core evolution phase. The black curve represents the simulation values while the red, dashed line represents the theoretical scaling $\rhoc \propto \vc^{2\gamma/(\gamma-2)}$ assuming a value of $\gamma=2.2$. This power law scaling and $\gamma$ value are a good fit to the simulation. \emph{Right panel}: The dissipative-to-elastic scattering time ratio $\tscattercorediss(t=0)/\tscattercore(t=0)$, where $t=0$ represents the beginning of the core evolution phase. The black dots represent all the fixed energy loss fluid simulations and the red, dashed curve represents the empirical fit to $(1+\etac)^{-p}$, where $\etac$ is defined in Eq.~\ref{eq:etacdefinition}. The empirical fit, assuming a value of $p=0.28$, provides a reasonable fit to the simulated points in the small $\etac$ regime, i.e., $\etac\ll 10$, where our analytic assumptions hold. Deviation from the power law becomes prominent for $\etac\sim 10$ where the simulations approach the moderately dissipative regime. \href{https://github.com/sandipmroy/dissipative_sidm_analysis_scripts/blob/main/analysis_script.ipynb}{\faFileCode[regular]} \href{https://zenodo.org/records/24326315}{\faDatabase}
}
\vspace{-1em}
\end{figure*}

\subsection{Solving for the Core Collapse Timescale}

With the self-similar scaling laws and gravothermal fluid equations defined, we can now approximate the core collapse timescale of the system. Ignoring the coring phase, we set the initial time $t=0$ at the beginning of the core evolution phase, immediately proceeding core formation. In this phase, the self-similar solution holds and we can approximate the inner density and velocity dispersion as constant core quantities:\footnote{Constant in radius, in the inner halo, not constant in time.} $\rho(r\ll \rc) = \rhoc$ and $v(r\ll \rc) = \vc$. Integrating Eq.~\ref{eq:sidm_entropy_equation} over the inner core volume, we approximate the result as follows:\footnote{Recall that $\Mc = 4\pi \rc^3\rhoc$, hence the factor of $1/3$ in the first term of the integrated expression.}
\begin{align}
    \frac{\Mc\vc^2}{3}D_t \log\left(\frac{\vc^3}{\rhoc}\right) &\approx - L(\rc) - \frac{4}{3}\pi\rc^3\,\Lambdac \rhoc^2\,.
\end{align}

We will approximate the value of the core luminosity at $L(\rc)\approx \Alum\Lc$ where $\Alum$ is a dimensionless constant. We define the dimensionless ratio of the core luminosity to the volume-integrated dissipation rate as follows: 
\begin{align}
    \etac &= \frac{4\pi \rc^3\Lambdac \rhoc^2}{3 \Alum \Lc}\,.
\end{align}
This results in the following expression for the volume-integrated entropy evolution equation:
\begin{align}
    \frac{\Mc\vc^2}{3}D_t \log\left(\frac{\vc^3}{\rhoc}\right) &\approx - \Alum\Lc\left(1+ \etac\right)\,.
\end{align}

Given the self-similar scaling laws in Eqs.~\ref{eq:rhocscaling}--\ref{eq:Lcscaling}, the core quantities can be expressed in terms of a single core quantity. For illustrative purposes, we express all quantities in terms of the core velocity via the following derived scaling relations:
\begin{align}
    \frac{\rhoc}{\rhoc(0)} &= \left(\frac{\vc}{\vc(0)}\right)^{2\gamma\,/\,(\gamma-2)}\,,\\
    \frac{\Mc}{\Mc(0)} &= \left(\frac{\vc}{\vc(0)}\right)^{-2(3-\gamma)\,/\,(\gamma-2)}\,,\\
    \frac{\Lc}{\Lc(0)} &= \left(\frac{\vc}{\vc(0)}\right)^{(7\gamma-12)\,/\,(\gamma-2)}\,.
\end{align}

For ease of notation, we will define the dimensionless core velocity ratio $\vctwiddle = \vc/\vc(0)$. These relations result in the following form of the integrated entropy equation:
\begin{align}
    \frac{1}{3}\frac{\Mc(0)\vc(0)^2}{\Lc(0)}\,\vctwiddle^{-\frac{(3\gamma-2)}{(\gamma-2)}}D_t\log\left(\vctwiddle^{-\frac{(6-\gamma)}{(\gamma-2)}}\right) &\approx -\Alum(1 + \etac)\,.
\end{align}
The quantities $\Mc$, $\vc$, and $\Lc$ in $\etac$ are also similarly related to $\vc$, so the expression simplifies further to the following:
\begin{align}
    \frac{2}{9\beta}\left(\frac{6-\gamma}{\gamma-2}\right)\frac{\trelaxcore(0)}{\Alum} \frac{\vctwiddle^{\frac{-4(\gamma-1)}{(\gamma-2)}}}{(1+\etac)}D_t \vctwiddle &= 1\,,
\end{align}
where $\trelaxcore(0)$ is core relaxation timescale $\trelaxcore$ at the beginning of the core evolution phase.

In the limit of negligible bulk flow, we can simplify the Lagrangian derivative to $D_t \approx \partial_t$. We can then integrate this equation over the dimensionless velocity range $\vctwiddle=1$ to $\vctwiddle=\infty$, and thus derive an approximate collapse time $\tcolldiss$:
\newcommand{\trelaxcorediss}{t_{r,c,{\rm diss}}}
\begin{align}
    \tcolldiss &\approx \frac{2}{9\beta}\left(\frac{6-\gamma}{\gamma-2}\right)\frac{\trelaxcore(0)}{\Alum}\int_1^\infty d\vctwiddle\, \frac{\vctwiddle^{\frac{-4(\gamma-1)}{(\gamma-2)}}}{(1+\etac)}\,.
\end{align}

In the limit of zero dissipation, $\etac=0$. Thus, we can use this expression to approximate the collapse time in the purely elastic limit:
\begin{align}
    \tcoll &\approx \frac{2}{9\beta}\left(\frac{6-\gamma}{\gamma-2}\right)\frac{\trelaxcore(0)}{\Alum}\int_1^\infty d\vctwiddle\, {\vctwiddle^{\frac{-4(\gamma-1)}{(\gamma-2)}}}\,\notag\\
    &\approx \frac{2}{9\beta}\left(\frac{6-\gamma}{3\gamma-2}\right)\frac{\trelaxcore(0)}{\Alum}\,.\label{eq:tcoll_elastic}
\end{align}

For the purposes of this study, we want to derive the acceleration of core collapse caused by dissipation. So, we are interested in approximating the ratio of the collapse time with dissipation, $\tcolldiss$, to the collapse time without dissipation, $\tcoll$. The ratio, $\xi = \tcolldiss/\tcoll$, is explored in detail in Refs.~\cite{Essig2018,Batteas2026Core-collapseHalos} in the context of the fixed energy loss model (see Sec.~\ref{sec:dissipative_models}), making it a useful metric. With our approximation, $\xi$ is as follows:
\begin{align}
    \xi &= \frac{\tcolldiss}{\tcoll}\,,\notag\\
        &= \left(\frac{3\gamma-2}{\gamma-2}\right)\frac{\trelaxcorediss(0)}{\trelaxcore(0)} \int_1^\infty d\vctwiddle\, \frac{\vctwiddle^{\frac{-4(\gamma-1)}{(\gamma-2)}}}{(1+\etac)}\,,\label{eq:dissipative_collapse_ratio_integral_appendix}
\end{align}
where we have assumed that $\Alum$ and $\beta$ are the same in the elastic and weakly dissipative scenarios, and that $\trelaxcorediss$, the core relaxation timescale in the dissipative case, is different from $\trelaxcore$, the core relaxation timescale in the purely elastic case. The approximation of identical $\Alum$ likely breaks down in the regime of moderate-to-strong dissipation, i.e., $\tcool \lesssim \tscatter$, but is a useful approximation that simplifies our theoretical form of $\xi$ works remarkably well for most of the weakly dissipative parameter space (see Sec.~\ref{sec:effective_model_vs_sims}). Modifying the assumption of identical $\Alum$ by making $\Alum$ dissipation-dependent can readily be incorporated into this framework.

Note that in the main text in Eq.~\ref{eq:dissipative_collapse_ratio_integral}, we use $\tscattercore(0)$ instead of $\trelaxcore(0)$ but the ratio $\tscattercorediss(0)/\tscattercore(0)$ is equivalent to the ratio $\trelaxcorediss(0)/\trelaxcore(0)$ as the timescales each differ only by a constant scattering parameter $a$ which cancels out in this ratio. Thus, Eq.~\ref{eq:dissipative_collapse_ratio_integral_appendix} is equivalent to Eq.~\ref{eq:dissipative_collapse_ratio_integral}.

\section{Calibrating the Slope and Initial Scattering Time Parameters\label{sec:gamma_p_calibration}}

The slope parameter $\gamma$ which is an important input in the collapse timescale analytics is a numerically calibrated parameter. In order to calibrate $\gamma$, we use the scaling relations between the core density $\rhoc$ and core velocity $\vc$ during the core evolution phase of a purely elastic SIDM fluid simulation with $\sigmam/\sigmams = 0.1$. We show the relation in the left panel of Fig.~\ref{fig:gamma_p_calibration}. During the core evolution phase, the core velocity $\vc$ has a value in the range $0.3 \vs \lesssim \vc \lesssim 0.4\vs$ and follows a tight scaling relation with the central density $\rhoc$. Using the predicted scaling $\rhoc\propto \vc^{2\gamma/(\gamma-2)}$, we obtain a good fit for $\gamma\approx 2.2$, shown in the left panel of Fig.~\ref{fig:gamma_p_calibration}. Thus, we use the value $\gamma = 2.2$ throughout this study. 

Another numerically calibrated parameter is the index $p$ which describes the ratio of the initial dissipative scattering timescale to the initial elastic scattering timescale. We use the empirical functional form in Eq.~\ref{eq:initialcorescattertimescalefunction}. The reason for this choice is that when measuring the initial scattering timescale ratio using the fixed energy loss model simulations, the slow cooling simulations for which $\etac \ll 10$ display a power law scaling with $1+\etac$. We show this relationship in the right panel of Fig.~\ref{fig:gamma_p_calibration}. We plot the power law index $p=0.28$ which provides a good fit to the simulations with $1+\etac \ll 10$. The empirical power law is not a good fit for large $\etac \sim 10$ and this is precisely where our theory also breaks down and the simulations approach the moderate cooling regime. Note that in order to fit this data, we assume $\Alum = 2.3232\times 10^{-3}$ so both $\Alum$ and $p$ are implicitly being used together. Indeed, while the numerical parameters $p$ and $\Alum$ represent different quantities, they are both simultaneously determined by all the fiducial fixed energy loss fluid simulations.

We can compare the $\Alum$ value we derive here with that of previous work in the purely elastic SIDM literature. Specifically, assuming a homogeneous core in the purely elastic limit, Ref.~\cite{Balberg2002Self-InteractingCatastrophe} derives the quantity $c_1$ in Eq.~\ref{eq:c1_eigenval} using numerical simulations and reports a value of $1.903\times 10^{-3}$. Comparing to our homogeneous core approximation, $c_1 \approx 3\Alum$, so they derive an effective value $\Alum\approx 0.634\times 10^{-4}$. Similarly, using the analytic elastic collapse time formula in Eq.~\ref{eq:tcoll_elastic} and our predicted elastic collapse time for $\gamma=2.2$, Ref.~\cite{Koda2011GravothermalModel} implicitly also finds an effective value of $\Alum\approx 6.3\times 10^{-4}$. These elastic $\Alum$ values are a factor of $\approx 3.7$ lower than the dissipative $\Alum$ values that we derive. Thus, while our $\Alum$ fit agrees to within the same magnitude as previous studies, dissipation does alter the core luminosity calibration subtly. 

From these calibration processes, it is clear that a more detailed and physical treatment of the initial core formation stage and the energy transfer at the core boundary is necessary if our formalism is to be extended beyond the weakly dissipative regime. For example, a more detailed treatment could derive $\Alum$ as a function of the dissipation such that $\Alum$ approaches the typical elastic value in the non-dissipative limit. Additionally, Refs.~\cite{Schmidt2026CoolingHalos,Batteas2026Core-collapseHalos} carefully study the core density and velocity dispersion after core formation, and they provide phenomenological approximations of these core quantities as a function dissipative parameters. However, a physical, model-agnostic treatment of this coring process based on the cooling curve shape would greatly improve the generalization of this formalism. This is beyond the scope of this current work but merits further study.

\end{document}